\documentclass[
reprint,
groupedaddress, %
amsmath,
amssymb,
aip,
jcp,
floatfix,
]{revtex4-2}

\usepackage{bm}
\usepackage{comment}
\usepackage{graphicx}
\usepackage[english]{babel}
\usepackage{etoolbox}

\let\oldselectlanguage\selectlanguage
\renewcommand{\selectlanguage}[1]{%
  \ifcsundef{date#1}
    {\oldselectlanguage{english}}
    {\oldselectlanguage{#1}}%
}
\usepackage[
colorlinks=true,
citecolor=myBlue,
linkcolor=BrickRed,
urlcolor=blue,
breaklinks=true,
]{hyperref}
\usepackage{mathtools}
\usepackage{multirow}
\usepackage{booktabs} %
\usepackage{tabularx} %
\newcolumntype{C}{>{\centering\arraybackslash}X} %
\usepackage{subfigure}
\usepackage[normalem]{ulem}
\usepackage{wasysym}
\usepackage[usenames,dvipsnames]{xcolor}
\usepackage{tikz} %
\usepackage{import} %
\usepackage{chemformula} %
\usepackage{physics} %

\allowdisplaybreaks
\definecolor{myBlue}{rgb}{0.0, 0.47, 0.75}

\newcommand{\kT}{k_{\mathrm{B}}T}

\newcommand*\bv[1]{\ensuremath{\bm{\mathrm{#1}}}}
\newcommand*{\me}{\mathrm{e}}
\newcommand*\por{\ensuremath{\rho_{\mathrm{or}}}}
\newcommand*\pel{\ensuremath{\rho_{\mathrm{el}}}}
\newcommand*\wor{\ensuremath{\omega_{\mathrm{or}}}}
\newcommand*\wel{\ensuremath{\omega_{\mathrm{el}}}}
\newcommand*\psior{\ensuremath{\psi_{\mathrm{or}}}}
\newcommand*\psiel{\ensuremath{\psi_{\mathrm{el}}}}
\newcommand*\chior{\ensuremath{\chi_{\mathrm{or}}}}
\newcommand*\chiel{\ensuremath{\chi_{\mathrm{el}}}}
\newcommand*\Zors{\ensuremath{Z_{\mathrm{or},s}}}

\newcommand*\wS{\ensuremath{\omega_{s}}}
\newcommand*\w{\ensuremath{\omega}}

\newcommand*\phiS{\ensuremath{\varphi_{s}}}

\newcommand*\vS{\ensuremath{v_{s}}}
\newcommand*\mubarS{\ensuremath{\bar{\mu}_{s}}}

\newcommand*\Htotal{\ensuremath{\mathcal{H}}}

\newcommand*\Gt{\ensuremath{G_{\mathrm{t}}}}
\newcommand*\Gm{\ensuremath{G_{\mathrm{m}}}}
\newcommand*\Gor{\ensuremath{G_{\mathrm{or}}}}
\newcommand*\Gp{\ensuremath{G_{\mathrm{p}}}}
\newcommand*\lambdap{\ensuremath{\lambda_{\mathrm{p}}}}
\newcommand*\Gfield{\ensuremath{G_{\mathrm{field}}}}

\definecolor{palered}{RGB}{255,200,200}
\definecolor{paleblue}{RGB}{200,220,255}

\usepackage{xcolor} %

\def\wrap#1{[\kern-2pt[\thinspace{#1}\thinspace]\kern-2pt]}
\def\wrapsign#1#2#3{\wrap{{\textcolor{#2}{#1}}}\lower 4pt\hbox{\tiny #3}}

\begin{document}

\title{Field theory for interfacial electron transfer in solvent mixtures}

\author{Aditya Shah}
\email{aditya.shah@stanford.edu}
\affiliation{Department of Chemical Engineering, Stanford University, Stanford, CA 94305}

\author{Paul Rudnicki}
\affiliation{Department of Chemical Engineering, Stanford University, Stanford, CA 94305}

\author{Jian Qin}
\email{jianq@stanford.edu}
\affiliation{Department of Chemical Engineering, Stanford University, Stanford, CA 94305}

\date{\today}

\begin{abstract}
    The rate of interfacial electron transfer
depends on the solvent reorganization free energy $\lambda$.
Marcus's formula for $\lambda$
treats the solvent as a uniform linear dielectric,
an approximation that breaks down near ions and electrodes
and in mixtures.
We present a statistical field theory
for electron transfer
in solvent mixtures near an electrode
that resolves dielectric saturation and preferential solvation
while treating solvent size,
dipole moment,
and polarizability explicitly.
The theory
yields a compact expression for $\lambda$
that recovers Marcus's formula in the appropriate limits
and separates cleanly into terms
with distinct physical meanings.
Unlike Marcus's formula,
the theory captures dielectric saturation
and therefore distinguishes liquids with identical bulk permittivities
but different dipole densities.
It also shows that the drop in $\lambda$ near the electrode
departs from linear response
at a distance controlled by the radius of the ion's saturated shell,
which depends on the ion's valence
and the dipole density of the liquid.
In mixtures, preferential solvation makes local composition a slow variable,
so even nonpolar mixtures have a nonzero $\lambda$,
whereas Marcus's formula vanishes.
These predictions
are supported by constant-potential MD simulations
of the \ch{Fe^3+}/\ch{Fe^2+} couple
in water--methanol mixtures,
in which the theory reproduces both
the shape of the composition dependence of $\lambda$
and the asymmetry
between the reactant and product free-energy wells,
whereas linear response,
even with dielectric mixing rules,
captures neither.
\end{abstract}

\maketitle

\section{Introduction}
\label{sec:intro}

Interfacial electron transfer
is the fundamental kinetic step
underlying processes
from photosynthesis \cite{marcusElectronTransfersChemistry1985} to energy storage
\cite{bazantTheoryChemicalKinetics2013}.
Marcus established
the modern molecular picture
of electron transfer
by recognizing the critical role
of solvent reorganization
\cite{marcusTheoryOxidationReductionReactions1956, marcusElectronTransferReactions1993}.
In his framework,
reactant and product states
are typically represented by parabolic free-energy surfaces
of equal curvature
along a collective solvent coordinate,
a direct consequence of assuming linear dielectric response
\cite{kuharskiMolecularModelAqueous1988, kingInvestigationFreeEnergy1990}.

The curvature of these parabolas
is set by the reorganization free energy
$\lambda$,
which captures the cost
of moving the solvent
from the equilibrium configuration of one charge state
to that of another
while the charge is held fixed.
As a result, $\lambda$ is closely related to the activation energy,
and therefore the rate,
of an electron-transfer reaction.
For outer-sphere electron transfer
near an ideal metallic electrode,
Marcus derived the classic formula
\begin{equation}
\lambda_\mathrm{Marcus}
=
\frac{(\Delta q)^2}{8\pi\varepsilon_0}
\left(
\frac{1}{\varepsilon_\infty}
-
\frac{1}{\varepsilon_\mathrm{s}}
\right)
\left(
\frac{1}{a}
-
\frac{1}{2d}
\right),
\label{eq:marcus_lambda_electrode}
\end{equation}
where $\Delta q$ is the amount of charge transferred,
$a$ is the radius of the ion,
$d$ is the distance from the center of the ion to the electrode surface,
and $\varepsilon_\infty$ and $\varepsilon_\mathrm{s}$
are the optical and static permittivities of the solvent, respectively
\cite{marcusTheoryElectronTransferReactions1965}.
Extensions such as Marcus--Hush--Chidsey theory
\cite{chidseyFreeEnergyTemperature1991},
which integrates electron-transfer rates over the continuum of electronic states in a metal,
have successfully described systems
ranging from batteries
\cite{boyleTransientVoltammetryUltramicroelectrodes2020,
kurchinMarcusHushChidsey2020,
baiChargeTransferKinetics2014}
to bioelectrocatalysis
\cite{pandeyFrequencyPotentialDependence2017}.

These approaches
typically represent the solvent
as a spatially uniform linear dielectric.
Near ions and electrodes,
this approximation can fail in several ways.
First,
the intense electric fields
in the vicinity of an ion or a charged surface
lead to nonlinear dielectric effects,
such as dielectric saturation
\cite{boothDielectricConstantWater1951, alperFieldStrengthDependence1990}.
Second,
the electrode further breaks symmetry
by excluding solvent,
screening the ion through induced charge,
and producing an anisotropic dielectric response
with distinct in-plane ($\varepsilon_\parallel$)
and out-of-plane ($\varepsilon_\perp$)
components
\cite{bonthuisDielectricProfileInterfacial2011, bonthuisProfileStaticPermittivity2012,
fumagalliAnomalouslyLowDielectric2018}.
Third,
and most critically for solvent mixtures,
preferential solvation causes
the local composition around an ion
to differ substantially from the bulk
\cite{marcusPreferentialSolvationIons1989,
marcusPreferentialSolvationIons2007,
marcusPreferentialSolvationIons2007a,
chenHighVoltageLithiumMetalBatteries2018,
goodwinTheoryCationSolvation2023a,
kimCorrelatingSolvationFree2025}.
Such mixtures are widespread in modern electrochemistry,
as in commercial battery electrolytes
\cite{xuNonaqueousLiquidElectrolytes2004,
xuElectrolytesInterphasesLiIon2014}.
Because electron transfer is extremely sensitive
to the local environment
\cite{barthelHowDoesSolvent2001},
accounting for these effects is essential
for understanding and predicting interfacial electron transfer.

Atomistic simulations can resolve these phenomena
but require
carefully validated force fields
\cite{roseSolventFreeEnergies1995,
strausCalculationSolventFree1995,
hartnigMolecularDynamicsSimulations2001,
hartnigSolventReorganizationElectron2003,
hartnigMolecularDynamicsSimulation2004,
reedElectrochemicalChargeTransfer2008,
bedrovMolecularDynamicsSimulations2019,
coelloescalanteMicroscopicOriginTwistDependent2024}
or
electronic-structure methods
\cite{blumbergerRedoxFreeEnergies2006,
zengInitioQMMM2008,
ambrosioExternalReorganizationEnergy2025,
teuffelDeterminantsElectronTransfer2025}
and extensive sampling.
Experimental
studies are difficult to control and scale
across many solvent formulations.
In both cases,
connecting results
to underlying molecular-level mechanisms
is not straightforward.
Analytical models offer a complementary route
by directly linking a small set of physical parameters
to experimentally relevant quantities.

Theories of interfacial electron transfer
span a wide range of complexity.
At the simplest end is Marcus's formula
[Eq.~\eqref{eq:marcus_lambda_electrode}],
extended to mixtures
by estimating the permittivities from mixing rules
\cite{lorentzTheoryElectronsIts1952, bottcherDielectricsStaticFields1973, osterDielectricPropertiesLiquid1946, onsagerElectricMomentsMolecules1936}.
It is elegant and transparent
but treats the solvent as a linear, homogeneous dielectric
with no preferential solvation.
At the other end are molecular theories of the liquid,
such as integral-equation approaches
(the reference interaction site model, RISM
\cite{chandlerOptimizedClusterExpansions1972},
and 3D-RISM
\cite{kovalenkoThreedimensionalDensityProfiles1998}),
classical molecular density-functional theory
\cite{ramirezDensityFunctionalTheory2002,
jeanmairetMolecularDensityFunctional2019},
and nonlocal dielectric response theories
\cite{phelpsNonlocalElectrostaticEffects1990,
medvedevNonlocalEffectsOverscreening2002},
several of which have been applied directly to electron transfer
\cite{chongMolecularTheoryNonequilibrium1995,
jeanmairetMolecularDensityFunctional2019,
phelpsNonlocalElectrostaticEffects1990,
medvedevNonlocalEffectsOverscreening2002}.
These theories typically need
inputs like a molecular force field for the solvent
or bulk response functions,
which are often obtained from molecular simulations,
and each mixture composition requires its own calculation.

Between these extremes,
several approaches capture part of the needed physics.
Theories of electron transfer in bulk mixtures
have clarified how preferential solvation shapes the activation free energy
\cite{chandraSolventEffectsOutersphere1998}
and how composition changes the solvent dynamics
\cite{zusmanDynamicalSolventEffect1995},
but they were not developed for electrodes
and neglect the electronic polarizability of the solvent.
For solvation at electrodes,
nonlinear implicit solvation models such as VASPsol++
\cite{islamImplicitElectrolyteModel2023}
capture dielectric saturation and ionic screening
but are designed for equilibrium solvation,
whereas $\lambda$
also requires a nonequilibrium state
in which only the electronic polarization of the solvent
equilibrates with the new charge.

What is needed is a theory that resolves
nonlinear dielectric response and preferential solvation
in both equilibrium and nonequilibrium states,
yet is simple enough
to require only a few molecular properties.
Dipolar self-consistent field theory (DSCFT)
offers such a framework
\cite{nakamuraIonSolvationLiquid2012,zhuangMolecularlyBasedTheory2015,
zhuangMolecularBasedTheoryElectronTransfer2016}.
It describes each solvent 
using just three molecular parameters:
its permanent dipole moment,
polarizability,
and molecular volume.
Because permanent and induced dipoles enter DSCFT separately,
it cleanly distinguishes the fast electronic polarization of the solvent
from its slower orientational and compositional response,
as the nonequilibrium state requires.
It has successfully estimated the
solvation free energies
\cite{nakamuraIonSolvationLiquid2012}
as well as
reorganization free energies
for electron transfer between two ions in bulk solution
\cite{zhuangMolecularlyBasedTheory2015,zhuangMolecularBasedTheoryElectronTransfer2016}.
However, DSCFT has not yet been applied
to the electrode--electrolyte interface,
where the electrode breaks translational symmetry
and changes the electrostatic environment of the ion.

In this work,
we extend DSCFT to describe electron transfer
between an ion and a planar electrode
in solvent mixtures.
We build on the work of Zhuang and Wang
for electron transfer between two ions in bulk solution
\cite{zhuangMolecularlyBasedTheory2015,
zhuangMolecularBasedTheoryElectronTransfer2016},
while addressing the new phenomena introduced by the electrode,
such as the exclusion of solvent from the half-space behind the electrode
and an electrode response that screens the transferred charge
and polarizes all of the surrounding solvent.
We derive a new compact expression for $\lambda$
that reduces
to Marcus's formula [Eq.~\eqref{eq:marcus_lambda_electrode}]
under the appropriate limits
and decompose it
into
physically interpretable terms
that depend on solvent properties.

After deriving DSCFT for the electrode--electrolyte interface
(Sec.~\ref{sec:ft_derivation}),
we examine
where and why the solvent departs from linear response
(Sec.~\ref{sec:results}).
First,
we show that,
unlike Marcus's formula [Eq.~\eqref{eq:marcus_lambda_electrode}],
DSCFT captures nonlinear dielectric effects.
These effects make $\lambda$ depend on the reactant valence
and distinguish pure liquids
that share bulk permittivities
but differ in dipole density.
Second,
we examine
how the electrode and its image change the solvent response
as the ion approaches the electrode.
Third,
we isolate the effect of local composition,
a further slow variable in mixtures,
by studying mixtures of nonpolar liquids.
Finally,
we test DSCFT against constant-potential molecular dynamics (MD) simulations
of the \ch{Fe^3+}/\ch{Fe^2+} couple
next to a metallic \ch{Fe} electrode
in water--methanol mixtures.
These simulations
highlight DSCFT's ability to
resolve both the composition dependence of $\lambda$
and the nonlinear effects
that change the curvature
of the reactant and product free-energy wells.
We close with extensions of this work,
including connections to kinetic theories
of interfacial electron transfer
(Sec.~\ref{sec:conclusion}).

\section{Derivation of field theory}
\label{sec:ft_derivation}

\begin{figure*}[t!]
	\centering
	\includegraphics[width=0.8\linewidth]{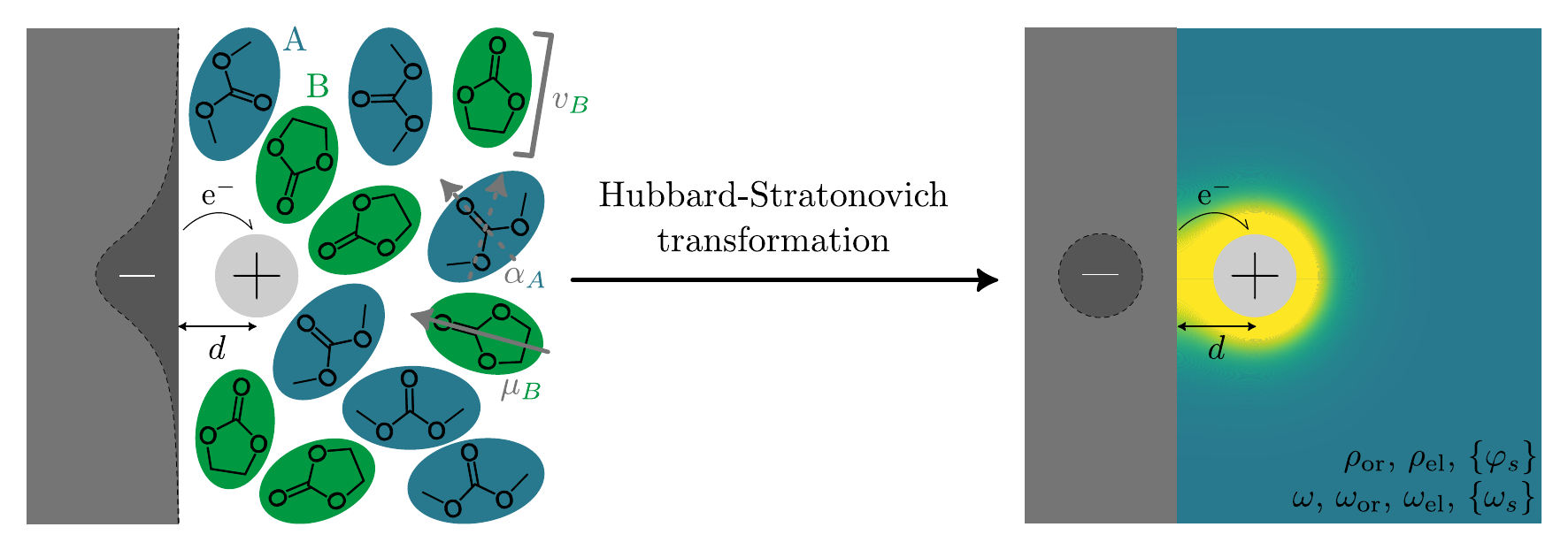}
	\caption{
    DSCFT maps a discrete solvent mixture near an electrode onto continuous fields.
    \textit{Left:} Molecular model of an ion undergoing electron transfer at distance $d$ from an electrode; each solvent species is defined by its molecular volume $v$, permanent dipole $\bar\mu$, and polarizability $\alpha$, while the ion induces a surface charge on the electrode.
    \textit{Right:} Discrete molecules become continuous fields, and the induced surface charge is replaced by a tunable image charge.
}
	\label{fig:transformation}
\end{figure*}

Our approach closely follows
the DSCFT framework of Zhuang and Wang
\cite{nakamuraIonSolvationLiquid2012,
zhuangMolecularlyBasedTheory2015,
zhuangMolecularBasedTheoryElectronTransfer2016}.
We first specify the molecular model
of the ion, electrode, and solvent mixture
(Sec.~\ref{sec:electrode_geometry}).
We then transform it into a field theory
and give the constitutive equations
for the equilibrium and nonequilibrium solvent states
involved in electron transfer
(Sec.~\ref{sec:mean_field_approx}).
From these states,
we obtain the solvation free energy
(Sec.~\ref{sec:solvation_free_energy})
and derive a compact expression for the reorganization free energy
(Sec.~\ref{sec:reorganization_free_energy}).
Both decompose into physically interpretable pieces,
and \(\lambda\) reduces exactly to Marcus's formula
(Eq.~\eqref{eq:marcus_lambda_electrode})
in the appropriate limits.
To compare DSCFT
and Marcus's formula
on equal footing,
we evaluate them
using a linear-response reference
over the same domain
(Sec.~\ref{sec:linear_response}).
Details of the derivations are given in
Appendices~\ref{app:field_theory_derivation}
and~\ref{app:marcus_integral}.

\subsection{Model}
\label{sec:electrode_geometry}

We consider an ion of charge $q$
near a planar electrode
occupying the region $z < 0$,
with the electrode surface at $z = 0$,
as sketched in Fig.~\ref{fig:transformation}.
The ion is modeled as a point charge
at $\bv r_{\rm ion} = (0, 0, d)$
at the center of a spherical cavity of radius $a$
from which solvent is excluded.

The ion induces a polarization charge
on the surface of the electrode.
We treat its effect
on the system
through the method of images,
in which
the induced charge is replaced
by an image charge $\kappa_{\rm im} q$
at $\bv r_{\rm im} = (0, 0, -d)$,
the mirror image of the ion across the electrode surface.
The parameter $\kappa_{\rm im}$
sets the effective strength of the electrode response,
allowing for interpolation
between an ideal, grounded metal
($\kappa_{\rm im}=-1$)
and a finite electrode response
($\left| \kappa_{\rm im} \right| < 1$)
\cite{scalfiSemiclassicalThomasFermi2020}.
This approach has been shown
to reproduce the main qualitative trends
observed in atomistic simulations
of electrolytes at electrode surfaces
\cite{piredduMolecularPerspectiveInduced2021}.

The ion is surrounded
by a mixture of solvent species.
The mixture fills
all space outside both the electrode and the ion cavity,
denoted as
the solvent-accessible region
$\mathcal{S}$.
Each solvent species $s$ has molecular volume $\vS$,
polarizability $\alpha_s$,
and a permanent dipole of magnitude $\mubarS$
that can point in any direction.
Each solvent molecule responds to its environment
in three ways:
translation to a different location,
reorientation of its permanent dipole,
and deformation of its electron cloud
to produce an induced dipole.
Compared to the electron-transfer step,
translation and reorientation are slow.
Electronic polarization is fast
and follows the electron-transfer step
almost instantly.

This separation of timescales
defines the solvent states associated with electron transfer.
We denote by \(\mathrm{R}\) and \(\mathrm{P}\)
the equilibrium states of the reactant and the product,
respectively.
In these states,
both the fast and slow solvent responses
are in equilibrium with the ion's charge.
However,
in the nonequilibrium state \(\mathrm{P|R}\),
electronic polarization is equilibrated with the product charge,
while the slow variables, composition and orientation,
retain their values from \(\mathrm{R}\).
As an example,
for the half-reaction \ch{Fe^3+ + e^- -> Fe^2+},
\(\mathrm{P|R}\) is the state immediately after the transfer,
in which electronic polarization has relaxed around \ch{Fe^2+}
while composition and orientation
remain frozen at their \ch{Fe^3+} values.

To capture this difference in timescales,
we describe the charge densities arising
from
permanent and induced dipoles
separately:
\begin{align}
    \hat{\rho}_\mathrm{or}(\bv{r})
    &=
    -\sum_{s, i}
    \bm{\mu}_{s,i}
    \cdot
    \nabla\,\delta(\bv{r} - \bv{r}_{s,i}), \\
    \hat{\rho}_\mathrm{el}(\bv{r})
    &=
    -\sum_{s, i}
    \bv{p}_{s,i}
    \cdot
    \nabla\,\delta(\bv{r} - \bv{r}_{s,i}),
\end{align}
where $\bv{r}_{s,i}$,
$\bm{\mu}_{s,i}$,
and $\bv{p}_{s,i}$
are the position,
permanent dipole moment,
and induced dipole moment
of molecule $i$ of species $s$.
The charge density of the ion and its image is given by
\begin{equation}
    \hat{\rho}_c(\bv{r})
    =
    q\,\delta(\bv{r} - \bv{r}_\mathrm{ion})
    +
    \kappa_{\rm im}q\,\delta(\bv{r} - \bv{r}_\mathrm{im}).
\end{equation}
The total microscopic charge density is the sum of these three contributions:
\begin{equation}
    \hat\rho(\bv{r}) = \hat\rho_c(\bv{r}) + \hat\rho_{\rm or} (\bv{r}) +\hat\rho_{\rm el} (\bv{r}).
\end{equation}

The microscopic energy of the system is given by
\begin{equation}
  U
  = \frac{1}{2}\int\!\dd{\bv r}\!\int \!\dd{\bv r'}\,
  \frac{\hat{\rho}(\bv r)\,\hat{\rho}(\bv r')}{4\pi\varepsilon_0|\bv r-\bv r'|}
  + \sum_{s, i}\frac{\bv p_{s,i}^2}{2\alpha_s} -\frac{\kappa_{\rm im}q^2}{16\pi\varepsilon_0d},
  \label{eq:U_microscopic}
\end{equation}
where $\varepsilon_0$ is the vacuum permittivity.
The first term is the Coulomb energy,
with the factor of $1/2$
preventing double-counting of pairs.
The second term is the penalty
for deforming each molecule's electron cloud.
The third term
removes the double-counting
of the ion--image interaction in the Coulomb term.
The relative permittivity
of the solvent mixture
does not appear explicitly,
as it naturally emerges
as a consequence of
the permanent and induced dipoles.

\subsection{Field theory and mean-field approximation}
\label{sec:mean_field_approx}

We treat the solvent mixture
in a semi-grand canonical ensemble,
in which the chemical potential $\mu_s$
of each species $s$
sets the bulk composition,
subject to local incompressibility within
the domain \(\mathcal S\).
We transform the partition function based on discrete molecules
into one based on the continuous fields
on the right of Fig.~\ref{fig:transformation}
[Appendix~\ref{app:field_theory_derivation}],
using standard field-theoretic techniques
\cite{fredricksonMODELSMANYCHAINSYSTEMS2005,
abrashkinDipolarPoissonBoltzmannEquation2007,
levyDielectricConstantIonic2012},
as in previous work \cite{nakamuraIonSolvationLiquid2012,
zhuangMolecularlyBasedTheory2015,
zhuangMolecularBasedTheoryElectronTransfer2016}.
The local volume fraction \(\phiS\) of species \(s\)
reflects the molecules' positions,
while the orientational and electronic charge densities,
\(\por\) and \(\pel\),
track the permanent and induced dipoles.
These densities are averages over many molecules,
so their features on length scales below a molecular size
describe the collective response of the solvent
\cite{zhuangMolecularBasedTheoryElectronTransfer2016}.

Each density is paired with a conjugate field
(\(\wS\), \(\wor\), or \(\wel\))
that enforces its correspondence with the microscopic density.
The pressure-like field \(\w\) enforces incompressibility.
Because each response has its own pair of fields,
the fast electronic polarization can be relaxed
independently of the slow variables
in the nonequilibrium \(\mathrm{P|R}\) state.

The ensuing field-based partition function
[Eq.~\eqref{eq:app_field_partition}]
cannot be computed in closed form.
We instead evaluate it
in the mean-field approximation,
in which the free energy is the effective Hamiltonian \(\Htotal\)
[Eq.~\eqref{eq:app_field_hamiltonian}]
at the saddle point.
Each of the three solvent states
\(\mathrm{R}\), \(\mathrm{P}\), and \(\mathrm{P|R}\)
has its own saddle point,
at which the conjugate fields are purely imaginary.
To more easily relate
our theory
to classical electrostatics,
we replace them with real fields
\(\wor=-i\beta\psior\), \(\wel=-i\beta\psiel\), and \(\wS=i\beta u_s\)
\cite{zhuangMolecularlyBasedTheory2015}.
The potential \(\psior\) sets the orientational distribution
of the permanent dipoles,
and \(\psiel\) is the electrostatic potential
that polarizes the electron clouds.
The field \(u_s\) acts as a local pressure on species \(s\).

For the equilibrium \(\mathrm{R}\) and \(\mathrm{P}\) states,
both the fast and slow solvent responses equilibrate with the ion,
so we impose \(\delta\Htotal=0\) with respect to all fields.
As a result,
the orientational and electronic potentials are identical,
\(\psior=\psiel=\psi\),
and the species-dependent fields \(u_s\)
collapse to a single pressure \(u\)
that enforces incompressibility.
The resulting saddle-point equations are
\begin{align}
    \nabla\cdot\bv D &= \hat\rho_c,
    \label{eq:div_D}\\
    \bv D &= -\varepsilon_0(1+\chiel+\chior)\nabla\psi,
    \label{eq:constitutive}\\
    \phiS &= \phiS^\infty\Zors
    \exp\!\left[-\beta v_s u
    +\frac{\beta\alpha_s}{2}|\nabla\psi|^2\right],
    \label{eq:local_volfrac}\\
    \sum_s\phiS &= 1,
    \label{eq:volfrac_sum}
\end{align}
where \(\phiS^\infty\) is the bulk volume fraction of species $s$,
\(\beta=1/\kT\),
\(\Zors\) is the normalized orientational partition function
of a permanent dipole of species $s$,
and \(\chior\) and \(\chiel\)
are the local orientational and electronic susceptibilities
[Eqs.~\eqref{eq:Z_or_def},~\eqref{eq:chi_or_def},
and~\eqref{eq:chi_el_def}].
Together, Eqs.~\eqref{eq:div_D}--\eqref{eq:volfrac_sum}
determine \(\psi\), \(u\), and \(\{\phiS\}\)
for a given equilibrium charge state.

For the nonequilibrium state \(\mathrm{P|R}\),
we impose \(\delta\Htotal=0\) with \(\por\) and \(\{\phiS\}\)
frozen at their \(\mathrm{R}\)-state values,
allowing only the electronic polarization to relax
to the product charge density \(\hat\rho_c^{\mathrm P}\).
Because \(\por\) and \(\{\phiS\}\) are held fixed,
\(\psior\) remains at its \(\mathrm{R}\)-state value,
which in turn fixes \(\Zors\), \(\chior\), and \(\chiel\).
The resulting conditions are
\begin{align}
    \nabla\cdot\bv D&=\hat\rho_c^{\mathrm P},
    \label{eq:neq_div_D}\\
    \bv D&=-\varepsilon_0\bigl[
    (1+\chiel)\nabla\psiel+\chior\nabla\psior\bigr],
    \label{eq:neq_constitutive}\\
    \phiS&=\phiS^\infty\Zors
    \exp\!\left[-\beta v_s u_s
    +\frac{\beta\alpha_s}{2}|\nabla\psiel|^2\right].
    \label{eq:neq_local_volfrac}
\end{align}
In Eqs.~\eqref{eq:neq_div_D} and~\eqref{eq:neq_constitutive},
the relaxed electronic potential \(\psiel\)
no longer coincides with the frozen \(\psior\).
Whereas Eq.~\eqref{eq:local_volfrac} determines the equilibrium composition,
Eq.~\eqref{eq:neq_local_volfrac}
determines the fields \(u_s\) required
to keep \(\{\phiS\}\) fixed.

To compare DSCFT with Marcus's formula on equal footing,
we take \(\bv D\) to be the field of the point-charge ion and its image,
as in earlier work
\cite{nakamuraIonSolvationLiquid2012,
zhuangMolecularlyBasedTheory2015,
zhuangMolecularBasedTheoryElectronTransfer2016},
and solve the constitutive relations locally.
Marcus's formula [Eq.~\eqref{eq:marcus_lambda_electrode}]
uses the same treatment for \(\bv D\)
\cite{marcusTheoryElectronTransferReactions1965}.
Any difference is then only due to
nonlinear effects and preferential solvation.

\subsection{Solvation free energy}
\label{sec:solvation_free_energy}

For each solvent state,
we define the solvation free energy
\(G_{\rm solv}\)
as the free energy of the solvated system
minus two references,
both evaluated over \(\mathcal S\):
the same charge distribution in vacuum, \(G_{\rm ref}\)
[Eq.~\eqref{eq:reference_energy_geom}],
and uncharged solvent at its bulk composition \(\varphi_s^\infty\).
Evaluating \(\Htotal\)
at the corresponding saddle point
and subtracting these references
(Appendix~\ref{app:field_theory_derivation})
gives
\begin{align}
    G_{\rm solv}
    &=
    \int_{\mathcal S}
    \mathrm{d}\bv{r}
    \left[
    -\sum_s
    \left(
    u_s
    \varphi_s
    +
    \frac{\varphi_s-\varphi_s^\infty}{\beta \vS}
    \right)
    \right.
    \nonumber\\
    &\quad \left.
    + \varepsilon_0
    \left(
    \frac{1}{2}
    +
    \chi_{\rm el}
    \right)
    |\nabla\psi_{\rm el}|^2
    \right.
    \nonumber\\
    &\quad %
    +
    \varepsilon_0
    \chi_{\rm or}
    |\nabla\psi_{\rm or}|^2
    \Bigg]
    \nonumber\\
    &\quad
    -
    G_{\rm ref}.
    \label{eq:free_energy}
\end{align}

Eliminating \(u_s\) with Eq.~\eqref{eq:neq_local_volfrac}
and using Eq.~\eqref{eq:chi_el_def}
separates \(G_{\rm solv}\) into five physically interpretable contributions,
\begin{align}
    G_{\rm solv}
    &=
    \Gt
    +
    \Gm
    +
    \Gor
    +
    \Gp
    +
    \Gfield,
    \label{eq:free_energy_decomposition}
\end{align}
where
\begin{align}
    \Gt
    &= -
    \int_{\mathcal S}\!
    \mathrm{d}\bv{r}\,
    \sum_s \frac{\varphi_s-\varphi_s^\infty}{\beta v_s},
    \label{eq:G_t_definition} \\
    \Gm
    &=
    \int_{\mathcal S}\!
    \mathrm{d}\bv{r}\,
    \sum_s
    \frac{\varphi_s}{\beta v_s}
    \ln\left(\frac{\varphi_s}{\varphi_s^\infty}\right),
    \label{eq:G_m_definition} \\
    \Gor
    &=
    \int_{\mathcal S}\!
    \mathrm{d}\bv{r}\,
    \Big(
    \varepsilon_0\chi_{\rm or}|\nabla\psior|^2
    -
    \sum_s
    \frac{\varphi_s}{\beta v_s}
    \ln\Zors
    \Big),
    \label{eq:G_or_definition} \\
    \Gp
    &=\int_{\mathcal S}\!\mathrm{d}\bv r\,
    \sum_s \frac{\varphi_s}{v_s} \frac{|\bv p_s|^2}{2\alpha_s},
    \label{eq:G_p_definition} \\
    \Gfield
    &= \frac{\varepsilon_0}{2}
    \int_{\mathcal S}\!
    \mathrm{d}\bv{r}\,
    |\nabla\psiel|^2-G_{\rm ref}.
    \label{eq:G_field_definition}
\end{align}
Eqs.~\eqref{eq:G_t_definition}--\eqref{eq:G_p_definition}
collectively represent the cost of reorganizing the solvent
around the ion.
The field term [Eq.~\eqref{eq:G_field_definition}] is the electrostatic benefit of screening the ion,
balancing this cost.

The translational term
[Eq.~\eqref{eq:G_t_definition}]
is the free energy
associated with the net number of solvent molecules gained or lost around the ion,
relative to bulk solvent filling the same region.
This is relevant even in an incompressible liquid
when the species differ in size.
Displacing larger molecules
by smaller ones
packs more molecules into the same space
and decreases \(\Gt\).
In a pure solvent,
or when all species have equal molecular volume,
\(\Gt=0\).

The mixing term
[Eq.~\eqref{eq:G_m_definition}]
is the entropic penalty
for a local composition that differs from the bulk.
Each molecule of species \(s\) contributes
\(\kT\ln(\varphi_s/\varphi_s^\infty)\).
This is
positive where \(s\) is enriched
and negative where it is depleted,
so the effects of enriching one species
and depleting another partly cancel.
The cost is largest when the ion enriches
a species that is scarce in the bulk.

Together, \(\Gt\) and \(\Gm\)
represent the total cost
of redistributing solvent around the ion.
Their sum,
\begin{equation}
    \Gt+\Gm
    =\int_{\mathcal S}\!\mathrm{d}\bv r\,
    \sum_s\frac{1}{\beta v_s}
    \left[\varphi_s\ln\frac{\varphi_s}{\varphi_s^\infty}
    -\varphi_s+\varphi_s^\infty\right],
    \label{eq:redistribution_cost}
\end{equation}
is always nonnegative
and vanishes
only when the composition is bulk-like everywhere,
\(\varphi_s=\varphi_s^\infty\),
as in a pure solvent.

Without an ion or electric field,
the permanent dipoles would be randomly oriented.
The orientational term \(\Gor\)
[Eq.~\eqref{eq:G_or_definition}]
is the entropic penalty
for biasing them away from this isotropic distribution.
It is present in any polar solvent,
pure or mixed.

The local electric field
of the ion, its image, and the surrounding dipoles
deforms the electron clouds of the solvent molecules
and induces dipoles.
The electronic polarization term \(\Gp\)
[Eq.~\eqref{eq:G_p_definition}]
is the nonnegative work stored in these deformations
and represents
the mean-field counterpart of the second term
of Eq.~\eqref{eq:U_microscopic}.

The field term \(\Gfield\)
[Eq.~\eqref{eq:G_field_definition}]
is the electrostatic field energy
relative to the same charge distribution in vacuum.
Screening by the solvent lowers this energy,
but the redistribution, orientational alignment, and polarization that produce the screening
raise the other four terms.
At equilibrium, these effects balance
and minimize the total free energy of the system.

\subsection{Reorganization free energy}
\label{sec:reorganization_free_energy}

The reorganization free energy \(\lambda\)
is the free-energy penalty
for holding the slow variables in their reactant configuration
after the ion charge switches to that of the product,
\begin{equation}
    \lambda
    =
    G_{\rm solv}^{\mathrm{P|R}}
    -
    G_{\rm solv}^{\mathrm{P}}.
    \label{eq:reorg_energy}
\end{equation}
In the \(\mathrm{P|R}\) state,
the slow variables
(solvent composition and orientation)
remain frozen at their reactant values,
so the product charge sits
inside the solvation shell of the reactant;
in the \(\mathrm{P}\) state,
those slow variables have relaxed around the product.
As a result,
\(\lambda\) reflects only
the cost of fluctuation in
the slow variables,
composition and orientation.
Because \(\mathrm{P}\) minimizes the free energy
over the slow variables at fixed product charge,
the frozen reactant configuration must have a higher free energy,
so \(\lambda\geq 0\).

To factor out the contributions to the barrier
and to the thermodynamic driving force,
we add and subtract \(G_{\rm solv}^{\mathrm{R}}\)
in Eq.~\eqref{eq:reorg_energy},
\begin{equation}
    \lambda
    =
    \left(G_{\rm solv}^{\mathrm{P|R}}-G_{\rm solv}^{\mathrm{R}}\right)
    -
    \left(G_{\rm solv}^{\mathrm{P}}-G_{\rm solv}^{\mathrm{R}}\right).
    \label{eq:reorg_cycle}
\end{equation}
The first difference is between \(\mathrm{P|R}\) and \(\mathrm{R}\),
which share the same slow variables,
so the translational, mixing, and orientational terms
[Eqs.~\eqref{eq:G_t_definition}--\eqref{eq:G_or_definition}]
cancel.
In addition,
these two states have the same
reactant electronic susceptibility
\(\chi_{\rm el}^{\mathrm R}\)
[Eq.~\eqref{eq:chi_el_def}].
Aside from the vacuum reference,
only the electronic polarization term \(\Gp\) and the field term \(\Gfield\) change
[Eqs.~\eqref{eq:G_p_definition} and~\eqref{eq:G_field_definition}].
Combining \(\Gp\) and \(\Gfield\) into a single integral
over \((1+\chi_{\rm el}^{\mathrm R})|\nabla\psiel|^2\)
yields
\begin{align}
    \lambda
    &=
    \frac{\varepsilon_0}{2}
    \int_{\mathcal S}
    \mathrm{d}\bv{r}\,
    \left(1+\chi_{\rm el}^{\mathrm{R}}\right)
    \left[
    \bigl|\nabla\psiel^{\mathrm{P|R}}\bigr|^2
    -
    \bigl|\nabla\psiel^{\mathrm{R}}\bigr|^2 \right]
    \nonumber\\
    &\quad
    -\left(G_{\rm ref}^{\mathrm P}-G_{\rm ref}^{\mathrm R}\right)
    -\left(G_{\rm solv}^{\mathrm{P}}-G_{\rm solv}^{\mathrm{R}}\right),
    \label{eq:reorg_compact}
\end{align}
where \(G_{\rm ref}^{\mathrm R}\) and \(G_{\rm ref}^{\mathrm P}\)
are the vacuum references
for the reactant and product charges
[Eq.~\eqref{eq:reference_energy_geom}].

When the solvent is treated as a uniform linear dielectric
and the electrode is perfectly metallic (\(\kappa_{\rm im}=-1\)),
Eq.~\eqref{eq:reorg_compact} reduces exactly to Marcus's formula
[Eq.~\eqref{eq:marcus_lambda_electrode}],
provided that the integral also includes
the field energy of the image charge inside the ion cavity
[Appendix~\ref{app:marcus_integral}].
Equation~\eqref{eq:reorg_compact} is thus
a compact, molecular generalization of Marcus's formula
to nonlinear and compositionally varying solvents.

To separate the contributions of the physical processes that underlie \(\lambda\),
we apply the decomposition of Eq.~\eqref{eq:free_energy_decomposition}.
As in Eq.~\eqref{eq:reorg_cycle},
the translational, mixing, and orientational terms
take their \(\mathrm{R}\) values in \(\mathrm{P|R}\),
so
\begin{equation}
    \lambda
    =
    \lambda_{\rm t}
    +
    \lambda_{\rm m}
    +
    \lambda_{\rm or}
    +
    \lambdap
    +
    \lambda_{\rm field},
    \label{eq:reorg_decomposition}
\end{equation}
with
\begin{align}
    \lambda_{\rm t}
    &=\Gt^{\mathrm{R}}-\Gt^{\mathrm{P}},
    \label{eq:lambda_t} \\
    \lambda_{\rm m}
    &=\Gm^{\mathrm{R}}-\Gm^{\mathrm{P}},
    \label{eq:lambda_m} \\
    \lambda_{\rm or}
    &=\Gor^{\mathrm{R}}-\Gor^{\mathrm{P}},
    \label{eq:lambda_or} \\
    \lambdap
    &=\Gp^{\mathrm{P|R}}-\Gp^{\mathrm{P}},
    \label{eq:lambda_p}\\
    \lambda_{\rm field}
    &=\Gfield^{\mathrm{P|R}}-\Gfield^{\mathrm{P}}.
    \label{eq:lambda_field}
\end{align}

The first three terms
compare the statistical cost of the reactant's shell
with that of the product's equilibrium shell.
This cost comes from the difference between the local composition
and the bulk composition
(\(\lambda_{\rm t}\) and \(\lambda_{\rm m}\))
and from the alignment of the solvent dipoles (\(\lambda_{\rm or}\)).
The last two terms
compare the product charge in the reactant's shell
with the same charge in its own shell.
The change in the work stored in induced dipoles (\(\lambdap\))
and the change in field energy (\(\lambda_{\rm field}\))
together measure how well the reactant's shell
screens the product charge.
Marcus's formula [Eq.~\eqref{eq:marcus_lambda_electrode}],
traditional experiments, and all-atom simulations
cannot readily resolve \(\lambda\) in such a way.

The translational and mixing terms
can be read together.
Their sum is the difference in redistribution cost
[Eq.~\eqref{eq:redistribution_cost}]
between the reactant and product shells.
The translational term reflects the difference
in the number of molecules
between the product's and reactant's shells.
When the reactant draws more molecules into its shell
than the product,
\(\lambda_{\rm t}\) is negative.

Although \(\Gp\geq0\) in each state,
the electronic polarization term can have either sign.
It arises because the two slow solvent structures
produce different local fields and electronic susceptibilities,
and hence different induced dipoles.
Similarly, when the reactant is more strongly solvated,
its shell can cost more to maintain than the product's own
(\(\lambda_{\rm or}>0\))
but screen the product charge better
(\(\lambda_{\rm field}<0\)).

\begin{figure*}[t]
    \centering
    \includegraphics[width=\textwidth]{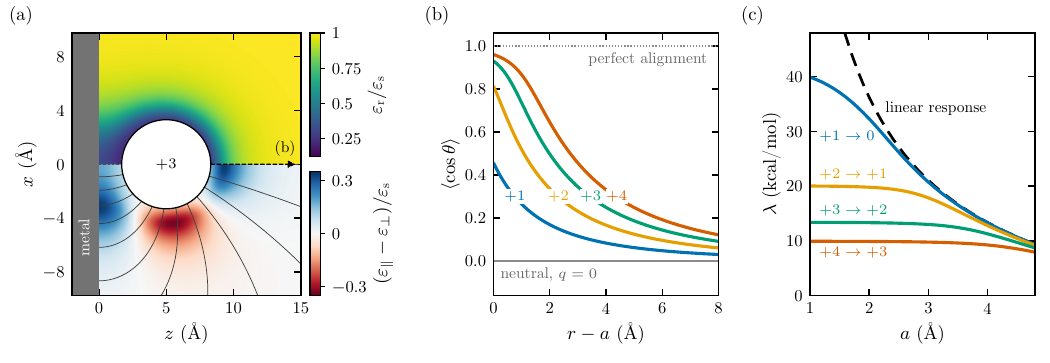}
    \caption{
    DSCFT captures dielectric saturation around highly charged ions, which lowers the reorganization free energy $\lambda$ as reactant valence increases.
    (a)~Local dielectric response around a $+3$ ion in water ($a=3.31~\text{\AA}$, $d=5~\text{\AA}$ from a metallic electrode). The local permittivity $\varepsilon_{\rm r}/\varepsilon_{\rm s}$ drops near the ion (top), and the directional permittivity difference $(\varepsilon_\parallel-\varepsilon_\perp)/\varepsilon_{\rm s}$ is positive where electric field lines run normal to the electrode and negative where they run parallel (bottom).
    (b)~Average dipole alignment $\langle\cos\theta\rangle$ along the dashed ray in~(a) versus distance from the cavity surface $r-a$. Higher charges align dipoles more strongly, leaving less alignment to relax on reduction.
    (c)~$\lambda$ versus cavity radius $a$ for four one-electron reductions at $d=5~\text{\AA}$. Linear response (dashed) gives one curve for all couples, whereas DSCFT drops further below it as reactant charge rises.
}
    \label{fig:res_ion}
\end{figure*}

\subsection{Linear-response reference}
\label{sec:linear_response}

DSCFT differs from Marcus's formula [Eq.~\eqref{eq:marcus_lambda_electrode}]
in two additional respects:
it integrates only over the solvent region \(\mathcal S\),
excluding the image field inside the ion cavity,
and it allows for any image coefficient \(\kappa_{\rm im}\),
whereas Marcus's formula assumes an ideal metal (\(\kappa_{\rm im}=-1\)).
To compare the two on equal footing for any \(\kappa_{\rm im}\),
we define \(\lambda_{\rm lin}\),
which uses the electrostatics and integration domain of DSCFT
but replaces the solvent with a uniform linear dielectric.
Any difference between \(\lambda\) and \(\lambda_{\rm lin}\)
is the result of
nonlinear dielectric effects and preferential solvation.

Evaluating Eq.~\eqref{eq:reorg_compact}
for a uniform linear dielectric
with the same integration domain as DSCFT
gives
\begin{equation}
    \begin{split}
    \lambda_{\rm lin}
    &=
    \frac{(\Delta q)^2}{8\pi\varepsilon_0}
    \left(
    \frac{1}{\varepsilon_\infty}
    -
    \frac{1}{\varepsilon_{\rm s}}
    \right)
    \\
    &\quad\times
    \left[
    \frac{1}{a}
    +
    \frac{\kappa_{\rm im}}{2d}
    -
    \frac{1}{4d}
    +
    \kappa_{\rm im}^2
    \left(
    \frac{1}{4d}
    -
    C(d,a)
    \right)
    \right].
    \end{split}
    \label{eq:reference_linear_reorganization}
\end{equation}
The solvent enters only through
\(1/\varepsilon_\infty-1/\varepsilon_{\rm s}\),
and only the transferred charge appears,
not the charge states themselves.
The terms in brackets represent contributions from
the Born solvation free energy of the ion \cite{bornVolumenUndHydratationswaerme1920},
the ion--image interaction energy,
the removal of the ion's field energy
from the electrode half-space,
and the addition of the image's field energy in $\mathcal{S}$,
in that order.
The quantity $C(d,a)$ represents the removal of the image's field energy in the ion cavity.
For a metal (\(\kappa_{\rm im}=-1\)),
the third and fourth terms cancel,
and the terms in brackets reduce to those of Marcus's formula
[Eq.~\eqref{eq:marcus_lambda_electrode}]
minus \(C(d,a)\).
Therefore, \(\lambda_{\rm lin}\) falls below Marcus's formula
by this correction alone.
The difference is greatest
when the ion is in contact with the electrode (i.e., \(d=a\)),
where \(\lambda_{\rm lin}\) is \(5.9\%\) lower than Marcus's formula.
Details are given in Appendix~\ref{app:marcus_integral}.

\section{Results}
\label{sec:results}
We first compare DSCFT with linear response in pure solvents,
varying both ion and solvent properties
(Sec.~\ref{sec:res_nonlinear}),
and then change the distance between the ion and the electrode
(Sec.~\ref{sec:res_electrode}).
We next isolate the contribution of local composition in mixtures
(Sec.~\ref{sec:res_composition}).
Finally, we compare DSCFT with constant-potential MD simulations
of the \ch{Fe^3+}/\ch{Fe^2+} couple in water--methanol mixtures
(Sec.~\ref{sec:res_md}).

Unless stated otherwise,
$\lambda$ is calculated
as $G_{\rm solv}^{\mathrm{P|R}} - G_{\rm solv}^{\mathrm{P}}$
[Eq.~\eqref{eq:reorg_energy}],
and every system consists of a single ion in solvent
at $d=5~\text{\AA}$ from the electrode
at $T=300$~K.
Since Marcus's formula [Eq.~\eqref{eq:marcus_lambda_electrode}]
gives only the outer-sphere contribution to $\lambda$,
we set $a=3.31~\text{\AA}$,
the hydrated radius of the \ch{Fe^2+} ion
\cite{sutinTheoryElectronTransfer1983,
kuharskiMolecularModelAqueous1988,
zhuangMolecularlyBasedTheory2015},
so that DSCFT also treats only the solvent
outside the inner coordination sphere.
The molecular parameters of water and methanol
are given in Table~\ref{tab:solvent_parameters}.
Grid resolutions and convergence tests
are given in Appendix~\ref{app:grid_convergence}.

\begin{table}[t]
    \caption{
        Molecular parameters of water and methanol
        \cite{zhuangMolecularBasedTheoryElectronTransfer2016},
        with the dipole density $\bar\mu/v$.
    }
    \label{tab:solvent_parameters}
    \begin{tabular*}{\columnwidth}{@{\extracolsep{\fill}}lcccc}
        \toprule
        Liquid & $\bar\mu$ (D) & $v$ (\text{\AA}$^3$) & $\alpha$ (\text{\AA}$^3$)
        & $\bar\mu/v$ (C/m$^2$) \\
        \midrule
        Water & $1.85$ & $30.0$ & $1.45$ & $0.21$ \\
        Methanol & $1.70$ & $67.3$ & $3.29$ & $0.084$ \\
        \bottomrule
    \end{tabular*}
\end{table}

\subsection{Nonlinear orientational response in pure solvents}
\label{sec:res_nonlinear}

\begin{figure*}[t]
    \centering
    \includegraphics[width=\textwidth]{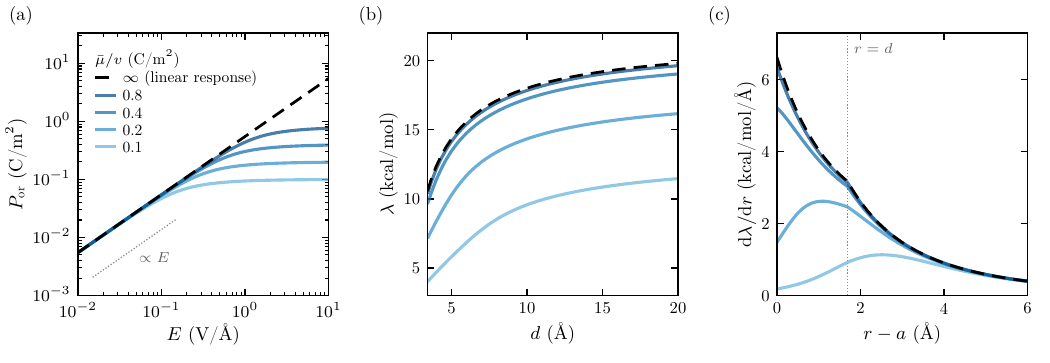}
    \caption{
    DSCFT distinguishes solvents with identical bulk permittivities by their dipole density $\bar\mu/v$, whereas linear response predicts the same reorganization free energy $\lambda$ for all of them.
    (a)~Orientational polarization $P_{\rm or}$ versus local electric field $E$ for four model liquids sharing $\varepsilon_\infty=1.8$ and $\varepsilon_{\rm s}=8$ (darker curves have higher $\bar\mu/v$); liquids with lower dipole density saturate at weaker electric fields, departing earlier from linear response (dashed, $\bar\mu/v\to\infty$).
    (b)~$\lambda$ versus electrode distance $d$ for $+3\to+2$ near a metallic electrode ($a=3.31~\text{\AA}$); lower dipole density shifts $\lambda$ further below linear response at all distances.
    (c)~Radial contribution $\mathrm d\lambda/\mathrm dr$ versus distance from the cavity surface $r-a$ at $d=5~\text{\AA}$ (dotted line marks $r=d$, where shells intersect the electrode); saturation suppresses reorganization in the shells nearest the ion while distant solvent remains linear.
}
    \label{fig:res_capacity}
\end{figure*}

Dielectric saturation is captured by
the Langevin response of the permanent dipoles.
The ion and its image set the displacement field $\bv D$,
and the solvent response sets the electric field $\bv E$
that acts on the dipoles.
A strong electric field aligns most dipoles
and leaves few free to respond further.
As a result,
the local permittivity
$\varepsilon_{\rm r}=|\bv D|/(\varepsilon_0|\bv E|)$
drops in the vicinity of the ion,
as shown in the upper half of Fig.~\ref{fig:res_ion}(a).
The drop is greatest
between the ion and the electrode,
where the displacement fields of the ion and image add together.

The anisotropic dielectric response
is also resolved by DSCFT.
In the lower half of Fig.~\ref{fig:res_ion}(a),
we compare the components of the differential permittivity tensor
$\partial\bv D/\partial(\varepsilon_0\bv E)$
parallel to the electrode, $\varepsilon_\parallel$,
and normal to it, $\varepsilon_\perp$.
Along the electric field, the solvent can respond
only by dipole alignment,
and saturation weakens this response,
whereas along the transverse direction,
partly aligned dipoles still tilt readily.
On the line through the ion perpendicular to the electrode,
the electric field is also perpendicular to the electrode,
so $\varepsilon_\perp$ is smaller than $\varepsilon_\parallel$.
In the plane through the ion parallel to the electrode,
the electric field runs predominantly parallel to it,
and the order reverses.
The anisotropy peaks at intermediate alignment,
reaching $0.33\,\varepsilon_{\rm s}$ on either side of the $+3$ ion,
because near full alignment the electric field also suppresses sideways tilting
and both components approach $\varepsilon_\infty$.

The saturation and the anisotropy both come from
the alignment of the solvent dipoles with the local electric field.
We quantify this alignment
using the average $\langle\cos\theta\rangle$,
where $\theta$ is the angle between a solvent's dipole
and the electric field $\bv E$ at that point.
This average ranges from $0$ for random orientations
to $1$ for full alignment.
As the distance from the ion decreases,
or the ion valence increases,
$\bv E$ grows stronger,
and the alignment in Fig.~\ref{fig:res_ion}(b) rises.
For example,
at the cavity surface, $\langle\cos\theta\rangle$ rises
from $0.46$ around a $+1$ ion to $0.93$ around a $+3$ ion.

This alignment controls how $\lambda$ depends on
both reactant valence and cavity radius.
In linear response,
all four examples of
one-electron reduction
in Fig.~\ref{fig:res_ion}(c)
collapse onto the black dashed curve.
In DSCFT,
however,
$\lambda$ falls below linear response
and levels off at small~$a$.
In a polar solvent,
$\lambda$ depends on how much the
orientations of the solvent dipoles
change between the two charge states.
So, solvent that stays strongly aligned in both states
will contribute little to $\lambda$.
Shrinking the cavity
only serves to increase the volume of saturated solvent around the ion,
so $\lambda$ stops growing as $1/a$ increases.

Raising the reactant valence has the same effect.
Reducing $+1\to 0$ represents a large change,
as the solvent alignment is removed entirely,
while reducing $+3\to +2$ lowers $\langle\cos\theta\rangle$ at the cavity surface only by 0.12.
The higher-valence reactant effectively quenches
the solvent orientation,
so its contribution to $\lambda$ is small.
In a linear dielectric, $\lambda$ depends only on the transferred charge,
so no choice of $\varepsilon_\infty$ and $\varepsilon_{\rm s}$ in Marcus's formula
reproduces this dependence on valence.

The degree of solvent saturation
depends on the liquid as well as on the ion.
Marcus's formula [Eq.~\eqref{eq:marcus_lambda_electrode}]
captures the effect of the solvent only through $\varepsilon_\infty$ and $\varepsilon_{\rm s}$.
However, in DSCFT, a solvent has three molecular parameters:
$v$, $\bar\mu$, and $\alpha$.
These map uniquely onto $\varepsilon_\infty$, $\varepsilon_{\rm s}$,
and the dipole density $\bar\mu/v$,
which represents the maximum possible orientational polarization of the liquid
[Appendix~\ref{app:parameter_map}].
This third parameter
allows DSCFT to distinguish between liquids
that have identical permittivities.
For example,
at $25\,^\circ\text{C}$, the permittivities $\varepsilon_{\rm s}$ and $\varepsilon_\infty$
of 1-propanol~\cite{chmielewskaDielectricPropertiesMethanol2009}
and acetone~\cite{maryottCircularBureauStandards1951,
chenDensitiesViscositiesRefractive2005}
differ by at most $4\%$,
and those of methanol~\cite{chmielewskaDielectricPropertiesMethanol2009}
and acetonitrile~\cite{gagliardiStaticDielectricConstants2007,
iloukhaniDensitiesViscositiesExcess2009}
by at most $10\%$.
However, acetone and acetonitrile
have $1.7$ and $1.8$ times the $\bar\mu/v$~\cite{nelsonSelectedValuesElectric1967}
of 1-propanol and methanol, respectively.

To isolate the effect of dipole density,
we compare four model liquids with identical bulk permittivities,
$\varepsilon_\infty=1.8$ and $\varepsilon_{\rm s}=8$,
but different dipole densities $\bar\mu/v=0.1$, $0.2$, $0.4$, and $0.8$~C/m$^2$.
The lowest values are typical of real polar solvents
such as methanol and water (Table~\ref{tab:solvent_parameters}).

We plot
the orientational polarization $P_{\rm or}$
against the local electric field $E$
in Fig.~\ref{fig:res_capacity}(a).
At small $E$, all four liquids respond linearly
with the same slope, set by their shared permittivity.
Their polarization, however, cannot exceed the dipole density $\bar\mu/v$,
which is reached at full alignment.
A liquid with a lower dipole density reaches this ceiling at a smaller $E$
and bends away from linear response earlier.
The two permittivities fix $\bar\mu^2/v$
(Appendix~\ref{app:parameter_map}),
so at fixed permittivity a lower dipole density means fewer but larger dipoles.
This departure from linear behavior
sets in when $\beta\bar\mu E\approx 1$,
where the energy of a solvent dipole in the electric field
becomes comparable to the thermal energy.
In the limit $\bar\mu/v\to\infty$,
the dipoles become infinitely small and infinitely dense
(ideal dipoles),
so the liquid never saturates and recovers the linear dielectric
underlying Marcus's formula.

Because all four liquids share $\varepsilon_\infty$ and $\varepsilon_{\rm s}$,
linear response predicts
the same $\lambda$ at every electrode distance $d$.
In DSCFT, however,
lower dipole density causes stronger saturation in the ion's electric field
and pushes $\lambda$ further below linear response
at all distances,
as shown in Fig.~\ref{fig:res_capacity}(b).
To locate the crossover,
we resolve $\lambda$ at $d=5~\text{\AA}$
into contributions from spherical shells of radius $r$ centered on the ion.
Far from the cavity surface,
the electric field is so weak
that all four liquids respond linearly,
and every curve in Fig.~\ref{fig:res_capacity}(c)
merges with the linear-response curve.
In a linear dielectric,
the radial contribution to $\lambda$ peaks at the cavity surface.
However, in DSCFT,
saturation in the innermost shells
shifts the peak contribution outward
to intermediate distances,
where $E$ is strong enough to polarize the solvent
yet too weak to saturate it.

Lowering the dipole density lowers the contribution from the inner shells further
and pushes the peak farther from the ion.
For $\bar\mu/v=0.1$~C/m$^2$,
the shell at the cavity surface retains only $3\%$ of its linear value.
In all four liquids,
nearly all of the reduction from linear response
comes from the saturated inner shells.
Together with ion valence and cavity size,
the dipole density thus sets the radius of a saturated shell around the ion,
beyond which the solvent responds linearly.
We define this shell as the region around an ion in bulk
where the radial contribution to $\lambda$ lies more than $10\%$ below linear response,
and we call its radius $r_{\rm shell}$.
Saturation begins at $E\approx\kT/\bar\mu$,
which at fixed permittivity scales with $\bar\mu/v$.
In the linear regime, $|\bv D|=\varepsilon_0\varepsilon_{\rm s}E$,
so at fixed $\varepsilon_{\rm s}$
the displacement field at onset also scales with $\bar\mu/v$.
The ion's displacement field decays as $q_{\rm R}/r^2$,
so $r_{\rm shell}$ grows roughly as $(q_{\rm R}v/\bar\mu)^{1/2}$.

\subsection{Departure from linear response near the electrode}
\label{sec:res_electrode}

\begin{figure*}[t]
    \centering
    \includegraphics[width=\textwidth]{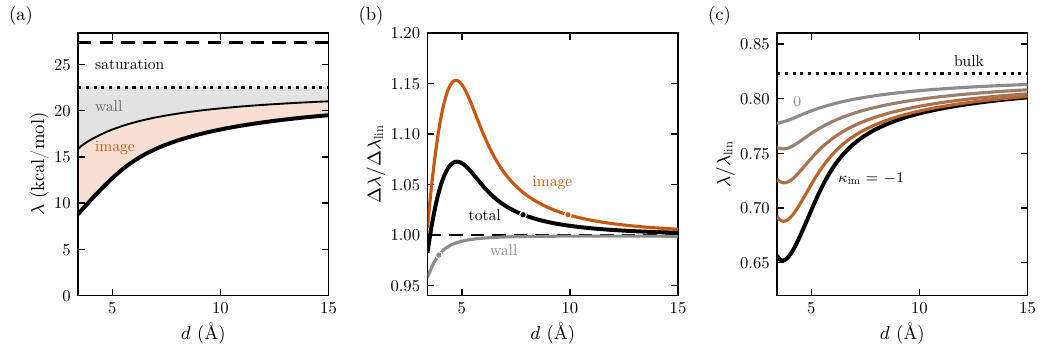}
\caption{
    In water, the image lowers the reorganization free energy $\lambda$ more than linear response predicts once the ion comes within about $10~\text{\AA}$ of the metal, whereas the wall lowers $\lambda$ less, and only once it cuts into the saturated shell around the ion.
    (a)~$\lambda$ versus electrode distance $d$ for $+3\to+2$ ($a=3.31~\text{\AA}$): linear response in bulk (dashed) and DSCFT in bulk, $\lambda(\infty)$ (dotted), next to a wall, $\lambda(d,0)$ (thin), and next to the metal, $\lambda(d,-1)$ (thick), where the second argument of $\lambda$ is $\kappa_{\rm im}$.
    The shaded bands are the wall drop $\lambda(\infty)-\lambda(d,0)$ (gray) and the image drop $\lambda(d,0)-\lambda(d,-1)$ (orange), and the band above them is the effect of saturation in bulk.
    (b)~Ratio of each drop to its linear-response value for the wall (gray), the image (orange), and their sum, the total drop $\Delta\lambda$ (black).
    Dots mark where each ratio first departs from $1$ by $2\%$.
    (c)~Ratio $\lambda/\lambda_{\rm lin}$ of DSCFT to linear response versus $d$ for the image coefficients $\kappa_{\rm im}=-1$ (metal, black), $-0.75$, $-0.5$, $-0.25$, and $0$ (wall, gray), shaded from orange to gray as $|\kappa_{\rm im}|$ decreases, and in bulk (dotted).
}
    \label{fig:res_electrode_water}
\end{figure*}

\begin{figure*}[t]
    \centering
    \includegraphics[width=\textwidth]{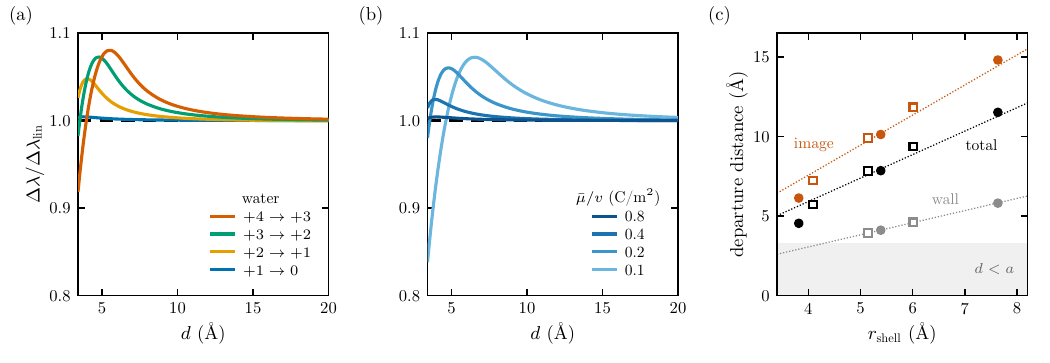}
\caption{
    The total drop $\Delta\lambda$ in the reorganization free energy $\lambda$ near the metal departs from linear response at a distance proportional to the radius $r_{\rm shell}$ of the ion's saturated shell.
    (a)~Ratio $\Delta\lambda/\Delta\lambda_{\rm lin}$ of the total drops in DSCFT and linear response versus electrode distance $d$ in water for the reductions $+1\to0$ through $+4\to+3$ ($a=3.31~\text{\AA}$); linear response gives $1$ for all of them (dashed).
    (b)~The same ratio for $+3\to+2$ in model liquids sharing $\varepsilon_\infty=1.8$ and $\varepsilon_{\rm s}=8$ (darker curves have higher dipole density $\bar\mu/v$).
    (c)~Distance at which the wall (gray), image (orange), and total (black) ratios first depart from $1$ by $2\%$ versus $r_{\rm shell}$, for the systems in (a) (squares) and (b) (circles) that have a saturated shell.
    Dotted lines are least-squares fits through the origin, with slopes $0.76$ (wall), $1.9$ (image), and $1.5$ (total).
    For the two thinnest shells, the wall ratio stays within $2\%$ of $1$ at every reachable distance, because its departure would lie at $d<a$ (shaded).
}
    \label{fig:res_electrode_shell}
\end{figure*}

The electrode lowers $\lambda$ in two ways.
First, it acts as a steric barrier,
reducing the amount of solvent that can contribute to $\lambda$.
Second,
its electronic response,
captured through the image charge,
partially cancels the transferred charge at long range.
As a result,
solvent far from the ion
responds to a net charge of only $(1+\kappa_{\rm im})\Delta q$.
For a perfectly grounded metallic electrode
($\kappa_{\rm im} = -1$),
this net charge vanishes,
and the ion and its image appear as a dipole
to distant solvent.
Because the field of a dipole
decays more quickly
than that of a bare ion
($1/r^3$ vs. $1/r^2$),
distant solvent is polarized less
and has a smaller contribution to $\lambda$.

Marcus's formula [Eq.~\eqref{eq:marcus_lambda_electrode}]
combines both effects in
the term $1/(2d)$.
To separate them in DSCFT,
we compute $\lambda$ for the $+3\to+2$ reduction
in three cases: bulk water,
next to a wall without an image ($\kappa_{\rm im}=0$),
and next to a metal ($\kappa_{\rm im}=-1$).
We plot the three results against $d$
in Fig.~\ref{fig:res_electrode_water}(a).

We denote
the decrease in $\lambda$ from bulk to the wall
the wall drop $\Delta\lambda^{\rm wall}$,
the further decrease from adding the image
the image drop $\Delta\lambda^{\rm im}$,
and their sum the total drop $\Delta\lambda$.
Each value is normalized by the prediction of a linear dielectric,
and we plot these ratios in Fig.~\ref{fig:res_electrode_water}(b).
Farther away from the electrode,
the drops in $\lambda$ predicted by
DSCFT and linear theory
are consistent, as expected.
Near the electrode,
the effects of the wall and image
become important and opposite.

The steric ``wall'' effects can
be attributed to the solvent excluded
behind the electrode.
Without the image effect,
the displacement field is not perturbed.
The solvent exclusion becomes relevant
only at short distance, and its contribution
is always negative.

The image charge
strengthens $\bv D$ on the near side of the ion,
which faces the metal,
and weakens it on the far side.
As a result, a competing non-monotonic dependence
in~$d$ is observed for~$\Delta \lambda^{\rm im}$
in Fig.~\ref{fig:res_electrode_water}(b).
The difference
can be accounted for by noting that,
in linear response,
the contribution of solvent to $\lambda$
grows as $|\bv D|^2$.
As a result,
solvent on the near side of the ion raises $\lambda$ more than that on the far side lowers it.
However,
in DSCFT,
saturated solvent on the near side of the ion adds little to $\lambda$.

To compare $\lambda$ itself with linear response,
we plot $\lambda/\lambda_{\rm lin}$ in Fig.~\ref{fig:res_electrode_water}(c)
for image coefficients ranging from $\kappa_{\rm im}=0$ (wall)
to $\kappa_{\rm im}=-1$ (metal).
In the bulk, $\lambda/\lambda_{\rm lin}=0.82$
due to dielectric saturation.
Next to the metal,
this ratio falls to $0.70$ at $d=5~\text{\AA}$ and to $0.66$ at contact,
so linear response overestimates $\lambda$ by $43\%$ at $d=5~\text{\AA}$,
twice its overestimate of $21\%$ in bulk.
The ratio falls because most of the solvent removed by the electrode
lies beyond the saturated shell and responds linearly,
so the shell supplies a larger share of $\lambda_{\rm lin}$.
A stronger image screens more of the distant solvent,
so the curves fall in order of $|\kappa_{\rm im}|$.

Raising the reactant valence and lowering $\bar\mu/v$
both enlarge the saturated shell
and change $\Delta\lambda/\Delta\lambda_{\rm lin}$ in the same way,
as shown in Figs.~\ref{fig:res_electrode_shell}(a) and~\ref{fig:res_electrode_shell}(b).
In water, from $+1\to0$ to $+4\to+3$,
the ratio departs from $1$ farther from the metal,
its peak shifts outward,
and the dip below $1$ near contact deepens.
The four model liquids from Sec.~\ref{sec:res_nonlinear}
show the same progression as $\bar\mu/v$ decreases.

When plotted against $r_{\rm shell}$,
as in Fig.~\ref{fig:res_electrode_shell}(c),
the distances at which the wall, image, and total ratios
first depart from $1$ by $2\%$
fall cleanly onto lines
through the origin.
The wall ratio departs once the ion comes within $0.76\,r_{\rm shell}$ of the metal,
the image ratio within $1.9\,r_{\rm shell}$,
and the total ratio within $1.5\,r_{\rm shell}$.
The radius $r_{\rm shell}$ alone gives a simple estimate
of where linear response fails near an electrode.

For the reduction $+3\to+2$ in water,
the total drop begins to depart from linear response at $d=7.8~\text{\AA}$.
In general,
this departure occurs at short ion--electrode distances,
which matters most for electron transfer
because the electronic coupling to the metal is strongest there
\cite{chidseyFreeEnergyTemperature1991,
finkleaElectrontransferKineticsOrganized1992,
gosaviNonadiabaticElectronTransfer2000}.
The exact percentages chosen for the departure threshold
and for the definition of $r_{\rm shell}$
change the slopes in Fig.~\ref{fig:res_electrode_shell}(c)
but do not affect the conclusion
that the departure distance scales with $r_{\rm shell}$.

\begin{figure*}[t]
    \centering
    \includegraphics[width=\textwidth]{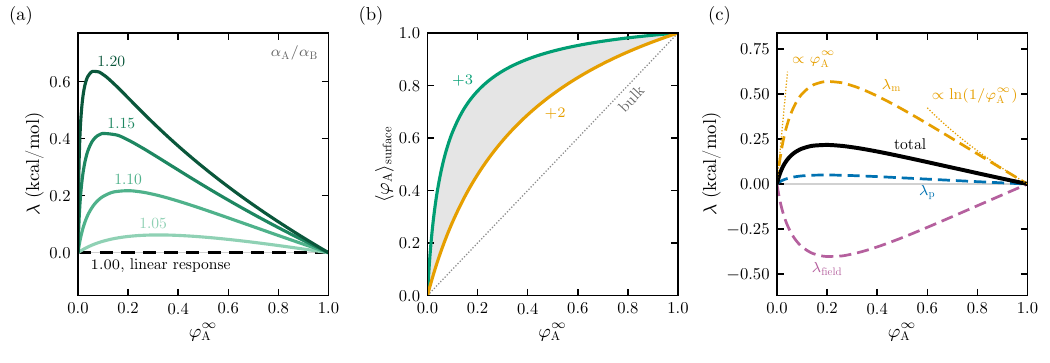}
    \caption{
    DSCFT predicts a nonzero reorganization free energy $\lambda$ in mixtures of nonpolar liquids because local composition acts as a slow variable, whereas linear response gives $\lambda=0$ at every composition.
    (a)~$\lambda$ versus bulk volume fraction $\varphi_{\rm A}^{\infty}$ for $+3\to+2$ near a metallic electrode in equal-volume nonpolar mixtures; any polarizability contrast $\alpha_{\rm A}/\alpha_{\rm B}>1$ yields positive $\lambda$, unlike linear response (dashed).
    (b)~Average volume fraction of the more polarizable species A at the cavity surface for $+3$ and $+2$ at $\alpha_{\rm A}/\alpha_{\rm B}=1.1$ versus bulk composition (dotted). The shaded gap marks the compositional mismatch that must relax on reduction.
    (c)~Decomposition of $\lambda$ at $\alpha_{\rm A}/\alpha_{\rm B}=1.1$ into mixing ($\lambda_{\rm m}$), electronic polarization ($\lambda_{\rm p}$), and field ($\lambda_{\rm field}$) terms. The negative field term largely, but not completely, offsets the mixing cost, whose endpoints follow linear and logarithmic dilute limits (dotted).
}
    \label{fig:res_nonpolar}
\end{figure*}

\subsection{Preferential solvation and composition as a slow variable}
\label{sec:res_composition}

\begin{figure*}[t]
    \centering
    \includegraphics[width=\textwidth]{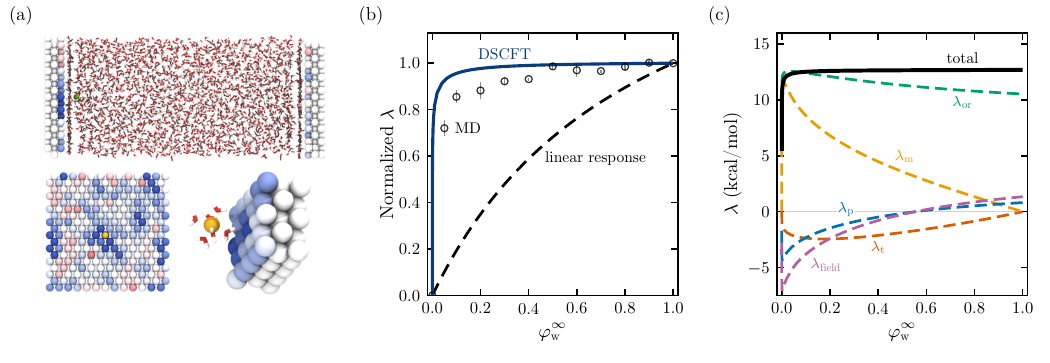}
    \caption{
    DSCFT reproduces the shape of the composition dependence of the reorganization free energy $\lambda$ seen in MD simulations of \ch{Fe^3+}/\ch{Fe^2+} in water--methanol mixtures.
    (a)~Snapshots of the simulation cell (top), the Fe(110) electrode beneath the ion (bottom left), and the \ch{Fe^3+} first solvation shell $5~\text{\AA}$ from the surface (bottom right), with electrode atoms colored from negative (blue) to positive (red) induced charge.
    (b)~Normalized $\lambda$, averaged over oxidation and reduction and scaled from $0$ in pure methanol to $1$ in pure water, versus bulk water volume fraction $\varphi_{\rm w}^{\infty}$ for DSCFT (solid), MD (points; mean and standard error over three replicas), and linear response (dashed).
    (c)~DSCFT decomposition of $\lambda$ for \ch{Fe^3+}$\to$\ch{Fe^2+} into different components. The sharp initial rise is driven by preferential hydration filling the \ch{Fe^3+} shell even at low bulk water volume fraction.
}
    \label{fig:res_water_methanol}
\end{figure*}

In solvent mixtures,
the local composition is another slow variable,
in addition to the orientation of permanent dipoles.
To examine this contribution,
we study a $+3\to+2$ reduction in a mixture of two nonpolar liquids,
A and B,
with $\bar\mu_{\rm A}=\bar\mu_{\rm B}=0$,
$v_{\rm A}=v_{\rm B}=70$~\AA$^3$,
$\alpha_{\rm B} = 4.0$~\AA$^3$,
and $\alpha_{\rm A}>\alpha_{\rm B}$.
Without permanent dipoles,
composition is the only slow variable
and $\lambda_{\rm or}=0$.
With equal molecular volumes, $\lambda_{\rm t}=0$,
so Eq.~\eqref{eq:reorg_decomposition} reduces to
$\lambda=\lambda_{\rm m}+\lambda_{\rm p}+\lambda_{\rm field}$.

A homogeneous mixture
has $\varepsilon_{\rm s}=\varepsilon_\infty$,
so Marcus's formula gives $\lambda=0$ at every composition.
DSCFT, however, resolves the local composition
and predicts a positive $\lambda$ whenever the polarizabilities differ,
as shown in Fig.~\ref{fig:res_nonpolar}(a),
even though each molecule responds only through its instantaneous electronic polarization.

This nonzero $\lambda$ occurs
because the $+3$ ion
draws more of the polarizable species A into its shell
than the $+2$ ion does.
To confirm this,
we plot the volume fraction of A at the cavity surface around both ions
in Fig.~\ref{fig:res_nonpolar}(b).
Immediately after reduction,
the frozen state $\mathrm{P|R}$ retains the A-rich reactant shell,
which is out of equilibrium with the $+2$ product ion.
The gray gap between the $+3$ and $+2$ curves
in Fig.~\ref{fig:res_nonpolar}(b)
shows this compositional mismatch,
which vanishes at both pure-liquid endpoints,
where no composition change is possible.
As A becomes more polarizable relative to B,
the ion pulls in A more strongly and fills its shell at lower bulk fractions,
so the maximum of $\lambda$ rises and shifts toward dilute A.

To see how this mismatch produces a positive $\lambda$,
we decompose $\lambda$ according to
Eq.~\eqref{eq:reorg_decomposition}.
The results are plotted in Fig.~\ref{fig:res_nonpolar}(c).
The mixing term $\lambda_{\rm m}$ is positive,
because holding the enriched reactant shell costs mixing entropy.
The field term $\lambda_{\rm field}$ is negative,
because the frozen, A-rich {\it nonequilibrium},
shell has a higher electronic susceptibility
and screens the product charge better
than the product's {\it equilibrium} shell does.
The electronic polarization term $\lambda_{\rm p}$ is small and positive.
At $\alpha_{\rm A}/\alpha_{\rm B}=1.1$ and $\varphi_{\rm A}^{\infty}=0.2$,
$\lambda_{\rm m}=0.57$, $\lambda_{\rm p}=0.05$,
and $\lambda_{\rm field}=-0.40$~kcal/mol
sum to the maximum $\lambda=0.22$~kcal/mol.

The enhanced dielectric screening partially
offsets the mixing cost.
The product's equilibrium shell minimizes the free energy
with respect to composition,
so the terms linear in the compositional mismatch cancel.

Near the limiting compositions,
the behavior of $\lambda_{\rm m}$
can be understood as follows.
When A is dilute,
the solvation shell takes up A
in proportion to its bulk fraction, as in Henry's law,
so $\lambda_{\rm m}$ grows linearly with $\varphi_{\rm A}^{\infty}$.
When B is dilute,
the shell is already filled with A,
and $\lambda_{\rm m}$ vanishes as
$\ln(1/\varphi_{\rm A}^{\infty})\approx1-\varphi_{\rm A}^{\infty}$.
This logarithmic dependence comes from the
chemical potential of nearly pure A,
as in Raoult's law.
To identify the prefactors
in these two limiting behaviors,
we define
$x=\beta(\alpha_{\rm A}-\alpha_{\rm B})E^2/2$,
the electronic free-energy gain, in units of $\kT$,
for replacing B with A in the local electric field $E$.
We then obtain
\begin{align}
    \lambda_{\rm m}&\simeq\varphi_{\rm A}^{\infty}\,\frac{\kT}{v}
    \int_{\mathcal S}\Bigl[(x-1)\me^{x}+1\Bigr]^{\rm R}_{\rm P}
    \,\mathrm d\bv r,
    &\varphi_{\rm A}^{\infty}&\to0,
    \label{eq:res_lambda_m_dilute_A}\\
    \lambda_{\rm m}&\simeq\ln\frac{1}{\varphi_{\rm A}^{\infty}}\,\frac{\kT}{v}
    \int_{\mathcal S}\Bigl[1-(1+x)\me^{-x}\Bigr]^{\rm R}_{\rm P}
    \,\mathrm d\bv r,
    &\varphi_{\rm A}^{\infty}&\to1,
    \label{eq:res_lambda_m_dilute_B}
\end{align}
where $[\cdots]^{\rm R}_{\rm P}$ denotes
the integrand evaluated in the reactant electric field
minus that in the product electric field,
with both fields computed in pure B for Eq.~\eqref{eq:res_lambda_m_dilute_A}
and in pure A for Eq.~\eqref{eq:res_lambda_m_dilute_B}.
Both prefactors depend only on $E$ in the pure liquids,
and the numerical $\lambda_{\rm m}$ approaches both limits,
drawn as dotted lines in Fig.~\ref{fig:res_nonpolar}(c),
without adjustable parameters.
In the dilute-A limit,
the integrand grows exponentially with $x$
because the electric field enriches the shell in A by the Boltzmann factor $\me^{x}$.
In the dilute-B limit,
the integrand is bounded above by $1$
because the electric field can at most expel the trace amount of B present.
Consequently, $\lambda_{\rm m}$ rises steeply from the A-poor end
and decays gently toward the A-rich end,
and $\lambda$ in Fig.~\ref{fig:res_nonpolar}(a) has the same shape.
The same Boltzmann enrichment of a dilute, strongly solvating species
makes $\lambda$ rise sharply with the first few percent of water
in water--methanol mixtures (Sec.~\ref{sec:res_md}).

\subsection{Comparison with constant-potential MD}
\label{sec:res_md}

\begin{figure*}[t]
    \centering
    \includegraphics[width=\textwidth]{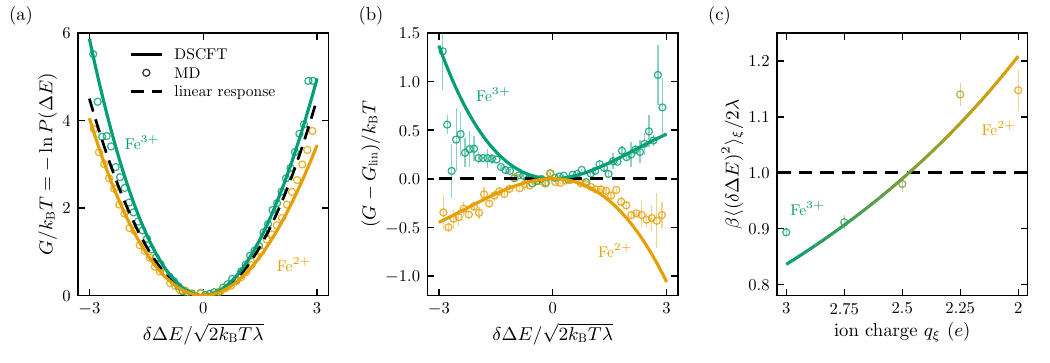}
    \caption{
    Both DSCFT (solid lines) and MD (points) give a stiffer well for \ch{Fe^3+} (green) than for \ch{Fe^2+} (orange) in pure methanol, a valence dependence that linear response (dashed line) cannot capture.
    (a)~Free-energy wells $G/\kT=-\ln P(\Delta E)$ versus the normalized energy-gap displacement $\delta\Delta E/\sqrt{2\kT\lambda}$ from each minimum.
    All linear-response behavior falls onto $G_{\rm lin}=(\delta\Delta E)^2/(4\lambda)$ (dashed black), making any departure from linearity immediately visible.
    (b)~Deviations from linear response, $G-G_{\rm lin}$, for the same points and curves, with standard errors across the three MD replicas.
    (c)~Normalized variance $\beta\langle(\delta\Delta E)^2\rangle_\xi/(2\lambda_{\rm MD})$ across the five MD charging windows $q_\xi$ (points) and curvature estimate $(2\lambda\,\partial^2G/\partial\Delta E^2)^{-1}$ across the DSCFT ion charges between $3e$ and $2e$ (curve) [Appendix~\ref{app:md_methods}].
    Linear response predicts $1$ (dashed), whereas both DSCFT and MD show the variance growing as valence decreases, reflecting the weaker electric field around the lower charge state.
}
    \label{fig:res_md_wells}
\end{figure*}

To test DSCFT,
we ran constant-potential MD simulations
of the \ch{Fe^3+}/\ch{Fe^2+} couple
in mixtures of water and methanol,
with a single ion held fixed $5~\text{\AA}$ from
a metallic Fe(110) electrode,
as pictured in Fig.~\ref{fig:res_water_methanol}(a).
We sampled $12$ compositions
across five charging windows
with three independent replicas each,
totaling $180$ simulations.
In each window, the ion carries a fractional charge between $+2$ and $+3$,
and we obtain $\lambda$ from the slope of the mean vertical energy gap
$\Delta E=E_{3+}-E_{2+}$ with respect to this charge
\cite{kingInvestigationFreeEnergy1990, tateyamaDensityfunctionalMoleculardynamicsStudy2005, blumbergerRedoxFreeEnergies2006}.
Details are given in Appendix~\ref{app:md_methods}.

We first examine how preferential solvation
shapes the composition dependence of $\lambda$ (Sec.~\ref{sec:res_composition}).
To isolate the effect of composition,
we normalize $\lambda$ by
the difference between its values in pure water and pure methanol,
and focus on
$f(\varphi_{\rm w}^{\infty})
=[\lambda(\varphi_{\rm w}^{\infty})-\lambda(0)]/[\lambda(1)-\lambda(0)]$.
In linear response,
this normalization eliminates
the dependence on the ion radius
and the distance to the electrode,
so $f$ depends only on
how the mixture's permittivities vary with composition.
We obtain the permittivities
for the linear-response reference
from the pure-solvent DSCFT permittivities
using the Clausius--Mossotti \cite{lorentzTheoryElectronsIts1952, bottcherDielectricsStaticFields1973} and Onsager \cite{onsagerElectricMomentsMolecules1936, osterDielectricPropertiesLiquid1946} mixing rules,
as in previous work
\cite{zhuangMolecularBasedTheoryElectronTransfer2016}.
Because a uniform, linear dielectric includes neither
nonlinear dielectric effects
nor preferential solvation,
any departure of the DSCFT or MD curves
from the black dashed line
is due to these effects.

In Fig.~\ref{fig:res_water_methanol}(b),
both DSCFT (solid) and MD (points) depart sharply from linear response (dashed).
The reorganization free energy
rises steeply at low water content and quickly plateaus.
By $\varphi_{\rm w}^{\infty}=0.05$,
MD and DSCFT have already reached most of the full increase
($0.72$ and $0.92$, respectively),
whereas linear response only
changes gradually.
Across all interior compositions,
the root-mean-square error in $f$
is $0.08$ for DSCFT and $0.40$ for linear response.

This feature follows
from preferential solvation.
The ion's electric field draws water,
the liquid with the higher dipole density,
into the solvation shell,
so $\lambda$ rises while the shell fills
and levels off once the shell is hydrated
even though the bulk is still mostly methanol.
Although DSCFT captures the overall shape,
it predicts a steeper rise than MD.
The bulk water fraction needed to hydrate the shell
scales exponentially with the free energy gained
by replacing methanol with water near the ion,
so even a slight overestimate of this gain
shifts the transition to much lower water fractions.

In Fig.~\ref{fig:res_water_methanol}(c),
we decompose $\lambda$
into its components
to better understand the trend
for the reduction \ch{Fe^3+}$\to$\ch{Fe^2+}.
Because \ch{Fe^3+} has the stronger electric field,
a lower bulk water fraction is needed to
fill its shell with water.
At low water content, the frozen reactant shell is therefore far more water-rich
than the product's equilibrium shell.
The mixing term $\lambda_{\rm m}$,
the entropic cost of concentrating scarce bulk water into the reactant shell,
peaks sharply here and accounts for most of the initial rise in $\lambda$.
A similar spike appears in the experimentally measured reaction entropy
of Ru ammine couples in acetonitrile--dimethyl sulfoxide mixtures
\cite{blackbournElectrontransferReactionsMixed1989}.
As in the nonpolar mixtures (Sec.~\ref{sec:res_composition}),
the other terms largely offset this mixing cost,
with negative electronic polarization and field terms from better screening of \ch{Fe^2+}
by the water-rich reactant shell
and a negative translational term from packing smaller water molecules
at higher number density.

Above $\varphi_{\rm w}^{\infty}\approx0.1$,
the \ch{Fe^3+} shell is already filled with water
while the composition in the solvation shell of \ch{Fe^2+}
continues to change.
As the bulk water fraction rises and the compositional mismatch becomes less pronounced,
the mixing term and its offsetting translational, electronic polarization, and field terms
shrink together,
while farther from the ion a declining orientational term
balances rising electronic polarization and field terms.
From $\varphi_{\rm w}^{\infty}=0.1$ to $0.9$,
the mixing term drops from $8.6$ to $0.7$~kcal/mol,
whereas total $\lambda$ changes by only $0.2$~kcal/mol.

Dielectric saturation
(Sec.~\ref{sec:res_nonlinear})
affects the curvature
of the free-energy wells at the reactant and product charge states,
as shown in Fig.~\ref{fig:res_md_wells}.
In MD, we obtain each well as $G(\Delta E)/\kT=-\ln P(\Delta E)$
from the vertical energy gap $\Delta E$
sampled with the ion held at \ch{Fe^3+} or \ch{Fe^2+}.
In DSCFT, as in the MD charging windows,
we trace the wells by varying the ion charge.
At each charge state, we equilibrate the solvent,
freeze its orientational polarization,
and evaluate the free energy at \ch{Fe^3+} and \ch{Fe^2+}
with relaxed electronic polarization [Appendix~\ref{app:md_wells}].
In linear response, both wells are parabolas with the same curvature
\cite{matyushovModelingFreeEnergy2000, vuilleumierExtensionMarcusPicture2012}.
The variance of the gap fluctuation $\delta\Delta E$ about its mean
then gives $\beta\langle(\delta\Delta E)^2\rangle_\xi/2=\lambda$ at every charge.

Dielectric saturation breaks this symmetry
\cite{kakitaniNewEnergyGap1985,
tachiyaGeneralizationMarcusEquation1993,
yelleSolvationFreeEnergy1997}.
The stronger electric field of \ch{Fe^3+} aligns dipoles more strongly
and leaves less orientational polarization free to fluctuate,
so the \ch{Fe^3+} well is stiffer than the \ch{Fe^2+} well.
As explored in Fig.~\ref{fig:res_capacity},
liquids with lower dipole density saturate more readily,
so this phenomenon
is stronger
in methanol
than in water.

In methanol, the asymmetry is visible directly
in the wells of Fig.~\ref{fig:res_md_wells}(a).
We divide each method's energy gap by $\sqrt{2\kT\lambda}$,
using a common $\lambda$ for both charge states.
This causes
all linear-response wells
to collapse onto the same parabola,
shown as the dashed black line.
The deviation
of the \ch{Fe^3+} and \ch{Fe^2+} wells
from this parabola
measures the nonlinear response.
Both the DSCFT prediction and MD simulation show that
the \ch{Fe^3+} well exhibits
a positive departure from the parabola,
and the \ch{Fe^2+} well exhibits a negative departure.
In Fig.~\ref{fig:res_md_wells}(b),
we isolate the anharmonic effect
by subtracting the quadratic contributions.
Except
in the regime of large energy fluctuation,
the agreement between MD and DSCFT is nearly quantitative.

Measuring the variances of the five charging windows
from the MD simulations,
as shown in Fig.~\ref{fig:res_md_wells}(c),
offers another test.
Linear response fixes the normalized variance at $1$
regardless of the ion charge.
However,
in the MD simulations, the variance rises from $0.89$ at \ch{Fe^3+} to $1.15$ at \ch{Fe^2+}.
DSCFT captures this trend,
with the inverse of the local curvature of the well
rising from $0.84$ to $1.21$ over the same range,
because the weaker field of \ch{Fe^2+} leaves more orientational polarization free to fluctuate.
In water,
which has $2.5$ times the dipole density of methanol
(Table~\ref{tab:solvent_parameters}),
the asymmetry is weaker;
the MD variance changes only from $0.97$ to $1.01$,
and DSCFT gives $0.86$ to $1.15$.

It should be noted that,
despite the anharmonic correction
and the clear valence dependence shown in Sec.~\ref{sec:res_nonlinear},
the parabolic shape near the free-energy minima
remains an excellent approximation.
This can be rationalized as follows.
First,
most of the contribution to $\lambda$ comes from solvent
residing outside the saturated shell,
where the response stays close to linear,
so the curvature changes only gradually with charge.
Second,
one standard deviation of $\Delta E$ corresponds to a change in $q_\xi$
of only $e(2\beta\lambda)^{-1/2}$,
about $0.23e$ in DSCFT and $0.10e$ in MD,
so thermal fluctuations sample a narrow range of curvature.
Saturation therefore shows up mainly as a difference in curvature
between the two wells.
A parabolic shape alone,
however, does not justify
the assumption of a linear dielectric.
Under linear response,
both wells would have the same curvature,
so even parabolic wells would
need a nonlinear dielectric
to predict the different curvatures of the wells.

The two MD benchmarks test which species fill the solvation shell
and how strongly its dipoles align locally.
Linear response, with or without mixing rules, misses both effects,
and DSCFT captures both
with just three molecular parameters per liquid.

\section{Conclusions}
\label{sec:conclusion}

We have extended dipolar self-consistent field theory
\cite{nakamuraIonSolvationLiquid2012, zhuangMolecularlyBasedTheory2015, zhuangMolecularBasedTheoryElectronTransfer2016}
to electron transfer between an ion and a planar electrode
in solvent mixtures.
We derived a compact expression for $\lambda$
that separates cleanly into physically interpretable contributions
and recovers Marcus's formula [Eq.~\eqref{eq:marcus_lambda_electrode}]
in the linear-response limit.
By comparing DSCFT with a linear-response reference
over the same geometry,
we elucidated the different contributions from
the two terms of Marcus's formula.

We find that the assumption of a linear dielectric
breaks down within the shell of saturated solvent around the ion
and, when the ion is near the electrode,
in the solvent between the ion and the electrode.
As a result,
the $1/a$ term overestimates the contribution of the innermost solvent
at every distance from the electrode.
When the ion is far from the electrode,
the electrode acts mainly on distant solvent that responds linearly,
so the $1/(2d)$ term remains accurate.
Closer to the electrode,
the image and the wall act on saturated solvent,
and the electrode correction depends on the nonlinear response of the shell.
The radius of this shell, $r_{\rm shell}$, sets where this happens,
so it offers a simple estimate
of where the linear dielectric approximation breaks down near an electrode.

Within this shell,
the local response is controlled by the dipole density,
$\bar\mu/v$,
and, in mixtures,
by preferential solvation.
The dipole density
sets the field strength at which dipoles saturate
and distinguishes between solvents that share the same bulk permittivities.
Along with the ion's valence,
it sets $r_{\rm shell}$, the valence dependence of $\lambda$,
and the asymmetry between free-energy wells.

In mixtures,
preferential solvation turns the composition of the shell into a slow variable,
and,
in nonpolar liquids,
$\lambda$ is what remains of its mixing-entropy cost
after the better screening of the product charge
\cite{zhuangMolecularBasedTheoryElectronTransfer2016}.
Because the enrichment of the shell grows exponentially
with the free energy gained near the ion,
a trace cosolvent can dominate the contribution to $\lambda$
while barely changing the bulk permittivity.

Constant-potential MD simulations
of the \ch{Fe^3+}/\ch{Fe^2+} couple
in water--methanol mixtures
support these predictions.
DSCFT captures the key features
of the composition dependence
of $\lambda$ shown in the simulations,
with a root-mean-square error in the normalized $\lambda$ of $0.08$,
compared with $0.40$ for the uniform linear dielectric.
Furthermore,
DSCFT is able to resolve the anharmonicity
and valence dependence
of the free-energy wells.
In methanol,
both DSCFT and MD give a stiffer well for \ch{Fe^3+} than for \ch{Fe^2+},
which a linear dielectric cannot capture.

Future developments include
adding supporting electrolyte,
treating specific adsorption of a solvent component at the electrode
through a species-dependent surface potential
\cite{scalfiMolecularSimulationElectrodeSolution2021},
and modeling the redox-active ion with spread charge distributions
\cite{fongSpreadchargeModelElectric2026}.
More broadly,
DSCFT relates reorganization and solvation free energies
to solvent molecular properties and electrode geometry,
so it can supply molecularly grounded inputs to kinetic theories
such as Marcus--Hush--Chidsey theory
\cite{chidseyFreeEnergyTemperature1991, zengSimpleFormulaMarcus2014}
and coupled ion--electron transfer theory
\cite{fraggedakisTheoryCoupledIonelectron2021, bazantUnifiedQuantumTheory2023,
zhangLithiumionIntercalationCoupled2025},
particularly in mixed solvents,
where a homogeneous linear dielectric description is least reliable.
Such a connection would extend the present description of the energetics
to the rates of interfacial electron transfer.

\section*{Acknowledgments}
\label{sec:acknowledgments}
It is a pleasure to thank
Leonardo Coello Escalante,
Ethan Abraham,
Daniel Markiewitz,
Junghyun Yoon,
Prof.~\href{https://chemistry.berkeley.edu/people/david-limmer}{David T.\ Limmer},
and
Prof.~\href{https://cheme.mit.edu/profile/martin-z-bazant/}{Martin Z.\ Bazant}
for helpful advice and discussions.
We especially appreciate Leonardo's guidance
on setting up the molecular dynamics simulations
used to compute the reorganization free energies
in Sec.~\ref{sec:res_md}.
A.S. also thanks Chetan Chilkunda
for introducing him to OpenMM
and helping him learn to use it.

The molecular dynamics simulations
in this work
were performed on the
\href{https://www.sherlock.stanford.edu/}{Sherlock} cluster.
We thank Stanford University and
\href{https://srcc.stanford.edu/}{Stanford Research Computing}
for providing these computational resources and support.

This work was supported by the U.S. Department of Energy,
Office of Energy Efficiency and Renewable Energy, Vehicle
Technologies Office, through the Battery Materials Research
Program and the Battery500 Consortium.
A.S. is grateful for support
from the NSF Graduate Research Fellowship under Grant No.\ DGE-2146755,
the Stanford Graduate Fellowship,
and the Chevron Fellowship in Energy.

During the preparation of this work,
the authors used AI tools
(OpenAI's ChatGPT, Anthropic's Claude, and Google's Gemini)
to review and debug the numerical solver,
assist in writing data analysis and plotting code,
and brainstorm.
The authors take full responsibility
for the accuracy and integrity of the final text.

\section*{Author Declarations}

\subsection*{Conflict of Interest}
The authors have no conflicts to disclose.

\subsection*{Author Contributions}
\textbf{Aditya Shah:} Conceptualization (equal); methodology (lead);
software (lead); investigation (lead); formal analysis (lead);
validation (lead); visualization (lead); writing -- original draft (lead);
writing -- review and editing (equal).
\textbf{Paul Rudnicki:} Conceptualization (equal); methodology (supporting);
software (supporting); investigation (supporting); formal analysis (supporting);
validation (supporting).
\textbf{Jian Qin:} Conceptualization (equal); methodology (supporting);
supervision (lead); funding acquisition (lead); writing -- review and editing (equal).

\section*{Data Availability}
The data that support the findings of this study are openly available in Zenodo \cite{shahElectrodeDSCFTCodeData2026}
at \url{https://doi.org/10.5281/zenodo.25076945}.
The archive contains the DSCFT code, the scripts that generate every computed
figure, the processed MD data used in the figures, and the raw MD vertical
energy-gap time series.

\appendix
\section{Field-theoretic derivation}
\label{app:field_theory_derivation}

Here we outline the steps
from the particle model of Sec.~\ref{sec:electrode_geometry}
to the mean-field equations of Sec.~\ref{sec:mean_field_approx}.
The construction
uses standard techniques for an incompressible molecular fluid
\cite{fredricksonMODELSMANYCHAINSYSTEMS2005}
and
follows previous work
\cite{nakamuraIonSolvationLiquid2012,zhuangMolecularlyBasedTheory2015,
zhuangMolecularBasedTheoryElectronTransfer2016}.

\subsection{Particle partition function}

We treat the solvent in a semi-grand canonical ensemble
with the microscopic energy \(U\) of Eq.~\eqref{eq:U_microscopic}.
The microscopic number density of species \(s\) is
\(\hat n_s(\bv r)=\sum_i\delta(\bv r-\bv r_{s,i})\),
so \(\vS\hat n_s\) is the fraction of a volume element
occupied by that species.
In an incompressible liquid,
these fractions sum to one everywhere in \(\mathcal S\),
\begin{equation}
    \sum_s \vS\hat n_s(\bv r)=1.
    \label{eq:app_microscopic_incompressibility}
\end{equation}
Solvent is excluded from the ion cavity and the electrode,
so all molecular positions,
and the incompressibility constraint,
are restricted to \(\mathcal S\).
The partition function is
\begin{align}
\begin{split}
    \Xi
    &=
    \sum_{\{N_s\}}
    \prod_s
    \frac{\me^{\beta\mu_sN_s}}{N_s!\eta_s^{N_s}}
    \int
    \prod_s
    \left(
    \dd\bv r_s\,\dd\bm{\mu}_s\,\dd\bv p_s
    \right)^{N_s}
    \\
    &\qquad \times
    \delta\!\left[
    \sum_s \vS\hat n_s-1
    \right]
    \exp[-\beta U],
\end{split}
    \label{eq:app_particle_partition}
\end{align}
where the delta functional enforces
Eq.~\eqref{eq:app_microscopic_incompressibility} at every point.
The factors \(\eta_s\)
make the single-molecule integrals dimensionless
and only shift the reference chemical potentials.

\subsection{Field Hamiltonian}

We introduce collective fields
\(\por\), \(\pel\), and \(\phiS\)
through the identities
\begin{align}
    1
    &=
    \int\mathcal D\por\,
    \delta[\por-\hat{\rho}_{\rm or}],
    \\
    1
    &=
    \int\mathcal D\pel\,
    \delta[\pel-\hat{\rho}_{\rm el}],
    \\
    \delta\!\left[\sum_s\vS\hat n_s-1\right]
    &=
    \int\{\mathcal D\phiS\}\,
    \prod_s
    \delta[\phiS-\vS\hat n_s]
    \nonumber\\
    &\qquad\times
    \delta\!\left[\sum_s\phiS-1\right].
    \label{eq:app_field_identities}
\end{align}
The first two define smooth orientational and electronic
bound charge densities,
and the third rewrites the incompressibility constraint
in terms of the volume fractions.
Each delta functional is then written
as a functional Fourier integral over a conjugate field,
\(\wor\), \(\wel\), or \(\wS\),
with a pressure-like field \(\w\)
enforcing \(\sum_s\phiS=1\).
The Coulomb energy now depends only on the collective charge densities,
and the molecular coordinates enter only through
the coupling of each molecule to \(\wor\), \(\wel\), and \(\wS\).
The integral over \(N_s\) identical molecules therefore factorizes
into \((\me^{\beta\mu_s}Q_s)^{N_s}/N_s!\),
where \(Q_s\) is a single-molecule partition function,
and the sum over \(N_s\) gives \(\exp(\me^{\beta\mu_s}Q_s)\).
The result is
\begin{equation}
    \Xi
    =
    \int
    \mathcal D\por\,\mathcal D\pel\,
    \{\mathcal D\phiS\}\,
    \mathcal D\wor\,\mathcal D\wel\,
    \{\mathcal D\wS\}\,
    \mathcal D\w\,
    \me^{-\beta\Htotal},
    \label{eq:app_field_partition}
\end{equation}
with
\begin{widetext}
\begin{align}
\begin{split}
    \beta\Htotal
    &=
    \frac{\beta}{2}
    \int\dd\bv r\int\dd\bv r'\,
    \frac{\rho(\bv r)\rho(\bv r')}
    {4\pi\varepsilon_0|\bv r-\bv r'|}
    -i\int\dd\bv r\,
    \left[
    \wor\por+\wel\pel
    \right]
    +
    i\int_{\mathcal S}\dd\bv r\,
    \left[
    \sum_s \wS\phiS
    -
    \w\left(\sum_s\phiS-1\right)
    \right]
    \\
    &\quad
    -
    \sum_s
    \me^{\beta\mu_s}Q_s
    -\frac{\beta\kappa_{\rm im}q^2}{16\pi\varepsilon_0d},
\end{split}
    \label{eq:app_field_hamiltonian}
\end{align}
\end{widetext}
where \(\rho=\hat{\rho}_c+\por+\pel\).

\subsection{Single-molecule partition function}

The single-molecule partition function \(Q_s\)
integrates over the position, dipole orientation, and induced dipole
of one molecule in the fields.
After integration by parts,
a molecule at \(\bv r\) couples to the fields through
\(-i\bm{\mu}\cdot\nabla\wor(\bv r)-i\bv p\cdot\nabla\wel(\bv r)
+i\vS\wS(\bv r)\).
For a permanent dipole of fixed magnitude \(\mubarS\),
the orientation integral gives
\(4\pi\mubarS^2\sin(\mubarS|\nabla\wor|)/(\mubarS|\nabla\wor|)\).
The integral over the induced dipole,
weighted by \(\exp(-\beta\bv p^{\,2}/2\alpha_s)\),
is Gaussian.
Together,
\begin{align}
\begin{split}
    Q_s
    &=
    \frac{4\pi\mubarS^2}{\eta_s}
    \left(
    \frac{2\pi\alpha_s}{\beta}
    \right)^{3/2}
    \int_{\mathcal S}\dd\bv r\,
    \frac{
    \sin\left(\mubarS|\nabla\wor|\right)}
    {\mubarS|\nabla\wor|}
    \\
    &\qquad \times
    \exp\left[
    i\vS\wS
    -
    \frac{\alpha_s}{2\beta}
    \left(\nabla\wel\right)^2
    \right].
\end{split}
    \label{eq:app_single_particle_partition}
\end{align}

\subsection{Saddle-point equations}

The mean-field approximation evaluates
Eq.~\eqref{eq:app_field_partition}
at the saddle point of \(\Htotal\),
where the conjugate fields are imaginary.
We therefore introduce the real fields
\begin{equation}
    \wor=-i\beta\psior,
    \qquad
    \wel=-i\beta\psiel,
    \qquad
    \wS=i\beta u_s .
    \label{eq:app_real_field_variables}
\end{equation}

Varying \(\Htotal\) with respect to \(\por\) and \(\pel\) gives
\begin{equation}
    \psior(\bv r)
    =
    \psiel(\bv r)
    =
    \int\dd\bv r'\,
    \frac{\rho(\bv r')}
    {4\pi\varepsilon_0|\bv r-\bv r'|},
    \label{eq:app_potential_integral_relations}
\end{equation}
so both potentials equal the electrostatic potential
of the total charge,
\(-\varepsilon_0\nabla^2\psiel=\hat{\rho}_c+\por+\pel\).

Varying with respect to \(\w\) recovers \(\sum_s\phiS=1\),
and varying with respect to \(\phiS\) gives \(\wS=\w\),
so all \(u_s\) equal a common field \(u\).
Varying with respect to \(\wS\)
picks out the integrand of Eq.~\eqref{eq:app_single_particle_partition}
at \(\bv r\in\mathcal S\), times \(\vS\me^{\beta\mu_s}\).
Far from the ion and electrode the fields vanish,
which identifies the bulk volume fraction
\(\phiS^\infty
=\vS\me^{\beta\mu_s}(4\pi\mubarS^2/\eta_s)(2\pi\alpha_s/\beta)^{3/2}\).
Eliminating \(\mu_s\) in favor of \(\phiS^\infty\)
and using Eq.~\eqref{eq:app_real_field_variables},
\begin{equation}
    \phiS
    =
    \phiS^\infty
    \Zors
    \exp\left[
    -\beta\vS u_s
    +
    \frac{\beta\alpha_s}{2}
    \left(\nabla\psiel\right)^2
    \right],
    \label{eq:app_local_volume_fraction}
\end{equation}
where
\begin{equation}
    \Zors
    =
    \frac{
    \sinh\left(\beta\mubarS|\nabla\psior|\right)}
    {\beta\mubarS|\nabla\psior|}
    \label{eq:Z_or_def}
\end{equation}
is the normalized orientational partition function
of a permanent dipole.

Finally, varying with respect to \(\wor\) and \(\wel\)
sets the collective charge densities
equal to the mean bound charges in the local fields,
\(\por=-\nabla\cdot\bv P_{\rm or}\)
and \(\pel=-\nabla\cdot\bv P_{\rm el}\).
The mean permanent dipole is the Langevin response
\(\mubarS\mathcal L(\beta\mubarS|\bv E_{\rm or}|)\,
\bv E_{\rm or}/|\bv E_{\rm or}|\),
with \(\mathcal L(x)=\coth x-1/x\),
and the mean induced dipole is \(\alpha_s\bv E_{\rm el}\).
Multiplying by the local number density \(\phiS/\vS\)
and summing over species gives
\(\bv P_{\rm or}=\varepsilon_0\chior\bv E_{\rm or}\)
and \(\bv P_{\rm el}=\varepsilon_0\chiel\bv E_{\rm el}\),
with the local susceptibilities
\begin{align}
    \chior
    &=
    \sum_s
    \frac{\beta\mubarS^2}{\varepsilon_0\vS}
    \phiS
    \frac{
    \mathcal L\!\left(
    \beta\mubarS|\nabla\psior|
    \right)}
    {\beta\mubarS|\nabla\psior|},
    \label{eq:chi_or_def}
    \\
    \chiel
    &=
    \sum_s
    \frac{\alpha_s}{\varepsilon_0\vS}
    \phiS ,
    \label{eq:chi_el_def}
\end{align}
where \(\mathcal L(x)/x\to1/3\) as \(x\to0\).
Substituting these into the Poisson equation gives
\(\nabla\cdot\bv D=\hat{\rho}_c\) with
\begin{equation}
    \bv D
    =
    -\varepsilon_0
    \left[
    (1+\chiel)\nabla\psiel
    +
    \chior\nabla\psior
    \right].
    \label{eq:app_displacement_field}
\end{equation}
With \(\psior=\psiel=\psi\) and a common \(u\),
these are the equilibrium equations,
Eqs.~\eqref{eq:div_D}--\eqref{eq:volfrac_sum}.

For the nonequilibrium state \(\mathrm{P|R}\),
\(\por\) and \(\{\phiS\}\) are held at their \(\mathrm{R}\) values
and are not varied.
The potential \(\psior\) therefore keeps its \(\mathrm{R}\) value,
while the variation with respect to \(\pel\)
still makes \(\psiel\) the potential of the total charge,
now with the product charge.
Equation~\eqref{eq:app_displacement_field}
then gives Eqs.~\eqref{eq:neq_div_D} and~\eqref{eq:neq_constitutive}
with \(\psiel\neq\psior\).
Without the variation with respect to \(\phiS\),
the \(u_s\) need not coincide,
and Eq.~\eqref{eq:app_local_volume_fraction},
which is Eq.~\eqref{eq:neq_local_volfrac},
determines the species-dependent fields
that maintain the frozen composition.

For numerical evaluation, we take \(\bv D\) to be the superposition
of the vacuum displacement fields of the ion and image point charges.
This superposition satisfies \(\nabla\cdot\bv D=\hat\rho_c\).
In the equilibrium states,
the remaining relations in Eqs.~\eqref{eq:div_D}--\eqref{eq:volfrac_sum}
are then solved point by point
for the local field and composition.
In \(\mathrm{P|R}\),
\(\bv D\) is that of the product charges,
\(\psior\) and the composition keep their \(\mathrm{R}\) values,
and Eq.~\eqref{eq:neq_constitutive}
is solved point by point for \(\nabla\psiel\).

The vacuum reference \(G_{\rm ref}\) uses the same \(\bv D\).
Outside \(\mathcal S\) there is no solvent polarization,
so the field energies of the solvated system and of its reference
are equal there and cancel in \(G_{\rm solv}\),
as shown previously \cite{zhuangMolecularlyBasedTheory2015}.
All integrals in \(G_{\rm solv}\)
run over \(\mathcal S\) only.

\section{Linear-response limit of the compact expression}
\label{app:marcus_integral}

Here we evaluate Eq.~\eqref{eq:reorg_compact}
for a uniform linear dielectric.
We first reduce it to an integral
of the transferred displacement field,
then evaluate that integral over the solvent region \(\mathcal S\)
for a general image coefficient \(\kappa_{\rm im}\),
which gives \(\lambda_{\rm lin}\)
[Eq.~\eqref{eq:reference_linear_reorganization}],
and finally recover Marcus's formula [Eq.~\eqref{eq:marcus_lambda_electrode}]
and quantify the finite-cavity correction.

\subsection{Reduction to a displacement-field integral}

In this limit the solvent is a single, spatially uniform,
field-independent linear dielectric,
with \(\Gt=\Gm=0\),
\(1+\chiel=\varepsilon_\infty\),
and \(1+\chiel+\chior=\varepsilon_{\rm s}\).
The displacement field is set by the fixed charges alone,
so \(\mathrm{P|R}\) and \(\mathrm{P}\)
share \(\bv D^{\mathrm P}\),
and we write \(\Delta\bv D=\bv D^{\mathrm P}-\bv D^{\mathrm R}\).
In \(\mathrm R\),
\(\bv D^{\mathrm R}=\varepsilon_0\varepsilon_{\rm s}\bv E_{\rm el}^{\mathrm R}\).
In \(\mathrm{P|R}\),
the orientational polarization is frozen at its \(\mathrm R\) value, so
\(\bv D^{\mathrm P}
=\varepsilon_0\varepsilon_\infty\bv E_{\rm el}^{\mathrm{P|R}}
+\varepsilon_0(\varepsilon_{\rm s}-\varepsilon_\infty)\bv E_{\rm el}^{\mathrm R}\),
and hence
\begin{equation}
    \bv E_{\rm el}^{\mathrm{P|R}}
    =
    \bv E_{\rm el}^{\mathrm R}
    +
    \frac{\Delta\bv D}{\varepsilon_0\varepsilon_\infty}.
\end{equation}
The vacuum reference of each state is
\(G_{\rm ref}=(2\varepsilon_0)^{-1}\int_{\mathcal S}|\bv D|^2\,\dd\bv r\),
and its equilibrium solvation free energy is
\(G_{\rm solv}=(1/\varepsilon_{\rm s}-1)\,G_{\rm ref}\),
so the last two terms of Eq.~\eqref{eq:reorg_compact}
combine to
\(-(2\varepsilon_0\varepsilon_{\rm s})^{-1}
\int_{\mathcal S}(|\bv D^{\mathrm P}|^2-|\bv D^{\mathrm R}|^2)\,\dd\bv r\).
Substituting both results into Eq.~\eqref{eq:reorg_compact}
cancels the terms linear in \(\Delta\bv D\) and leaves
\begin{equation}
    \lambda_{\rm lin}
    =
    \frac{1}{2\varepsilon_0}
    \left(
    \frac{1}{\varepsilon_\infty}
    -
    \frac{1}{\varepsilon_{\rm s}}
    \right)
    \int_{\mathcal S}
    |\Delta\bv D|^2
    \,\dd\bv r .
    \label{eq:appendix_lambda_delta_D}
\end{equation}
Because \(\bv D\) is linear in the fixed charges,
\(\Delta\bv D\) is the vacuum displacement field
of a charge \(\Delta q\) and its image \(\kappa_{\rm im}\Delta q\).
The integral equals \(2\varepsilon_0\) times
the vacuum field energy of the transferred charge and its image.
We evaluate this energy next.
Only the transferred charge enters,
not the valences of the two ions.

\subsection{Vacuum reference energy}

With the ion charge \(q\) at \(\bv r_{\rm ion}=(0,0,d)\)
and the image charge \(q'=\kappa_{\rm im}q\) at \(\bv r_{\rm im}=(0,0,-d)\),
the vacuum field energy over \(\mathcal S\) splits into
real-charge, image, and cross terms,
\begin{equation}
    G_{\rm ref}
    =
    \frac{\varepsilon_0}{2}
    \int_{\mathcal S}|\bv E_q+\bv E_{q'}|^2\,\dd\bv r
    =
    U_{qq}
    +
    U_{q'q'}
    +
    U_{qq'} .
\end{equation}

For the real-charge term,
we use spherical coordinates centered on the ion.
Shells with \(a<r<d\) lie entirely in \(z>0\),
while for \(r>d\) only the solid angle
\(2\pi(1+d/r)\) lies in the electrolyte.
Integrating \(|\bv E_q|^2\propto r^{-4}\) over these shells gives
\begin{equation}
    U_{qq}
    =
    \frac{q^2}{8\pi\varepsilon_0}
    \left(
    \frac{1}{a}
    -
    \frac{1}{4d}
    \right).
    \label{eq:appendix_real_self_reference}
\end{equation}

The image term is finite,
since the image lies outside \(\mathcal S\).
Over the whole half-space \(z>0\),
the same construction gives \(q'^2/(32\pi\varepsilon_0d)\),
now centered on the image
and with solid angle \(2\pi(1-d/r)\) for \(r>d\).
From this we subtract the image field energy
inside the ion cavity \(B_a\),
\(q'^2/(32\pi^2\varepsilon_0)\int_{B_a}s^{-4}\,\dd\bv r\),
where \(s\) is the distance to the image.
In spherical coordinates \((r,\theta)\) about the ion,
\(s^2=4d^2+r^2+4dr\cos\theta\),
and the angular integral gives \(4\pi/(4d^2-r^2)^2\), so
\begin{align}
    \int_{B_a}
    \frac{\dd\bv r}{s^4}
    &=
    \int_0^a
    \frac{4\pi r^2\,\dd r}{(4d^2-r^2)^2}
    \nonumber\\
    &=
    \frac{2\pi a}{4d^2-a^2}
    -
    \frac{\pi}{2d}
    \ln\frac{2d+a}{2d-a}.
    \label{eq:appendix_image_cavity_integral}
\end{align}
The image term is therefore
\begin{equation}
    U_{q'q'}
    =
    \frac{q'^2}{8\pi\varepsilon_0}
    \left[
    \frac{1}{4d}
    -
    C(d,a)
    \right],
    \label{eq:appendix_image_self_reference}
\end{equation}
with the finite-cavity correction
\begin{equation}
    C(d,a)
    =
    \frac{1}{8d}
    \left[
    \frac{4ad}{4d^2-a^2}
    -
    \ln\frac{2d+a}{2d-a}
    \right].
    \label{eq:finite_cavity_correction}
\end{equation}
Expanding in \(a/2d\) shows that \(C>0\),
with \(C\simeq a^3/(48d^4)\) for \(a\ll d\),
since the image field is nearly uniform across a small cavity.
At contact, \(C(a,a)=(4/3-\ln3)/(8a)\).

The cross term needs no cavity correction.
Reflection in \(z=0\) leaves
\(\bv E_q\cdot\bv E_{q'}\) unchanged,
so the half-space integral is half the full-space cross energy.
Inside the cavity, \(\bv E_q\) is radial about the ion
and the image potential is harmonic,
so its spherical average about the ion is independent of radius
and the cavity contributes nothing.
Hence
\begin{equation}
    U_{qq'}
    =
    \frac{qq'}{16\pi\varepsilon_0 d}.
    \label{eq:appendix_cross_reference}
\end{equation}
This factor of $1/2$ is the same as the one in the image-energy correction in Eq.~(6), so the domain integral already accounts for this correction.
Summing
Eqs.~\eqref{eq:appendix_real_self_reference},~\eqref{eq:appendix_image_self_reference},
and~\eqref{eq:appendix_cross_reference}
with \(q'=\kappa_{\rm im}q\)
gives the vacuum reference
\begin{equation}
    G_{\rm ref}
    =
    \frac{q^2}{8\pi\varepsilon_0}
    \left[
    \frac{1}{a}
    +
    \frac{\kappa_{\rm im}}{2d}
    -
    \frac{1}{4d}
    +
    \kappa_{\rm im}^2
    \left(
    \frac{1}{4d}
    -
    C(d,a)
    \right)
    \right].
    \label{eq:reference_energy_geom}
\end{equation}
Setting \(q=\Delta q\)
and substituting into Eq.~\eqref{eq:appendix_lambda_delta_D}
gives Eq.~\eqref{eq:reference_linear_reorganization}.

\subsection{Reduction to Marcus's formula and finite-cavity correction}

For a grounded metal, \(\kappa_{\rm im}=-1\),
the third and fourth terms in the brackets of
Eq.~\eqref{eq:reference_linear_reorganization}
cancel apart from \(C(d,a)\).
The correction \(C(d,a)\) is the image's field energy
inside the ion cavity.
Marcus's formula [Eq.~\eqref{eq:marcus_lambda_electrode}]
implicitly counts this energy as well,
and including it cancels \(C(d,a)\), giving
\begin{equation}
    \lambda_{\rm Marcus}
    =
    \frac{{(\Delta q)}^2}{8\pi\varepsilon_0}
    \left(
    \frac{1}{\varepsilon_\infty}
    -
    \frac{1}{\varepsilon_{\rm s}}
    \right)
    \left(
    \frac{1}{a}
    -
    \frac{1}{2d}
    \right),
\end{equation}
which is exactly Marcus's formula.
Evaluated over \(\mathcal S\) instead,
\(\lambda_{\rm lin}\) is lower by
\(0.7\%\) at \(d=1.5a\), \(0.2\%\) at \(d=2a\),
and most at contact (\(d=a\)), where
\begin{equation}
    \left.
    \frac{\lambda_{\rm lin}-\lambda_\mathrm{Marcus}}
    {\lambda_\mathrm{Marcus}}
    \right|_{d=a}
    =\frac{\ln 3}{4}-\frac{1}{3}
    \approx -5.87\%.
    \label{eq:contact_cavity_correction}
\end{equation}
Both values use the same transferred charge,
cavity radius, and bulk permittivities,
and the denominator is Marcus's formula at contact.

\section{Numerical grid and convergence}
\label{app:grid_convergence}

\begin{figure}[t]
    \centering
    \begin{tikzpicture}[
    x=\columnwidth/6.8,
    y=\columnwidth/6.8,
    font=\footnotesize,
    sigma/.style={color=sigmacolor, line width=0.35pt},
    tau/.style={color=taucolor, line width=0.35pt},
    edge/.style={line width=0.6pt},
    backed/.style={fill=white, fill opacity=0.85, text opacity=1, inner sep=1.2pt},
]
    \definecolor{sigmacolor}{HTML}{0072B2}
    \definecolor{taucolor}{HTML}{D55E00}
    \definecolor{solventtint}{HTML}{EEF4F9}
    \def\d{2.5}  %
    \def\H{2.0}  %
    \def\R{6.2}  %
    \pgfmathsetmacro\f{sqrt(\d * \d - 1)}
    \pgfmathsetmacro\sone{ln(\d + \f)}  %

    \fill[solventtint] (0, -\H) rectangle (\R, \H);
    \fill[black!55] (-0.6, -\H) rectangle (0, \H);
    \node[white, rotate=90] at (-0.3, 1.1) {electrode};

    \begin{scope}
        \clip (0, -\H) rectangle (\R, \H);
        \foreach \k in {1, 2, 3} {
            \pgfmathsetmacro\s{\k * \sone / 4}
            \pgfmathsetmacro\c{\f / tanh(\s)}
            \pgfmathsetmacro\r{\f / sinh(\s)}
            \draw[sigma] (\c, 0) circle (\r);
        }
        \foreach \t in {45, 90, 135} {
            \pgfmathsetmacro\c{\f * cos(\t) / sin(\t)}
            \pgfmathsetmacro\r{\f / sin(\t)}
            \draw[tau] (0, \c) circle (\r);
        }
    \end{scope}
    \fill[white] (\d, 0) circle (1);

    \draw[sigma, edge] (0, -\H) -- (0, \H);
    \draw[sigma, edge] (\d, 0) circle (1);
    \draw[tau, edge] (0, 0) -- (\d - 1, 0);
    \draw[tau, edge] (\d + 1, 0) -- (\R, 0);

    \node[sigmacolor, above] at (0, \H) {$\sigma=0$};
    \node[sigmacolor] at (\d, 0) {$\sigma=\sigma_1$};
    \node[taucolor, backed, below=1.5pt] at ({(\d - 1) / 2}, 0) {$\tau=\pi$};
    \node[taucolor, above=1pt, inner sep=1.2pt] at (4.95, 0) {$\tau=0$};
\end{tikzpicture}
    \caption{
        Bispherical coordinates in a plane through the symmetry axis,
        drawn for \(d=2.5a\).
        Curves of constant \(\sigma\) (blue) are circles around the ion,
        from the electrode plane (\(\sigma=0\))
        to the cavity surface (\(\sigma=\sigma_1\)).
        Curves of constant \(\tau\) (orange) are arcs
        that run from the electrode to the cavity.
        The axis is \(\tau=\pi\) between them
        and \(\tau=0\) beyond the ion.
        The shaded electrolyte, the domain of integration,
        maps onto the rectangle
        \(0<\sigma<\sigma_1\), \(0<\tau<\pi\).
        Lines are drawn at steps of \(\sigma_1/4\) and \(\pi/4\).
    }
    \label{fig:app_bispherical}
\end{figure}
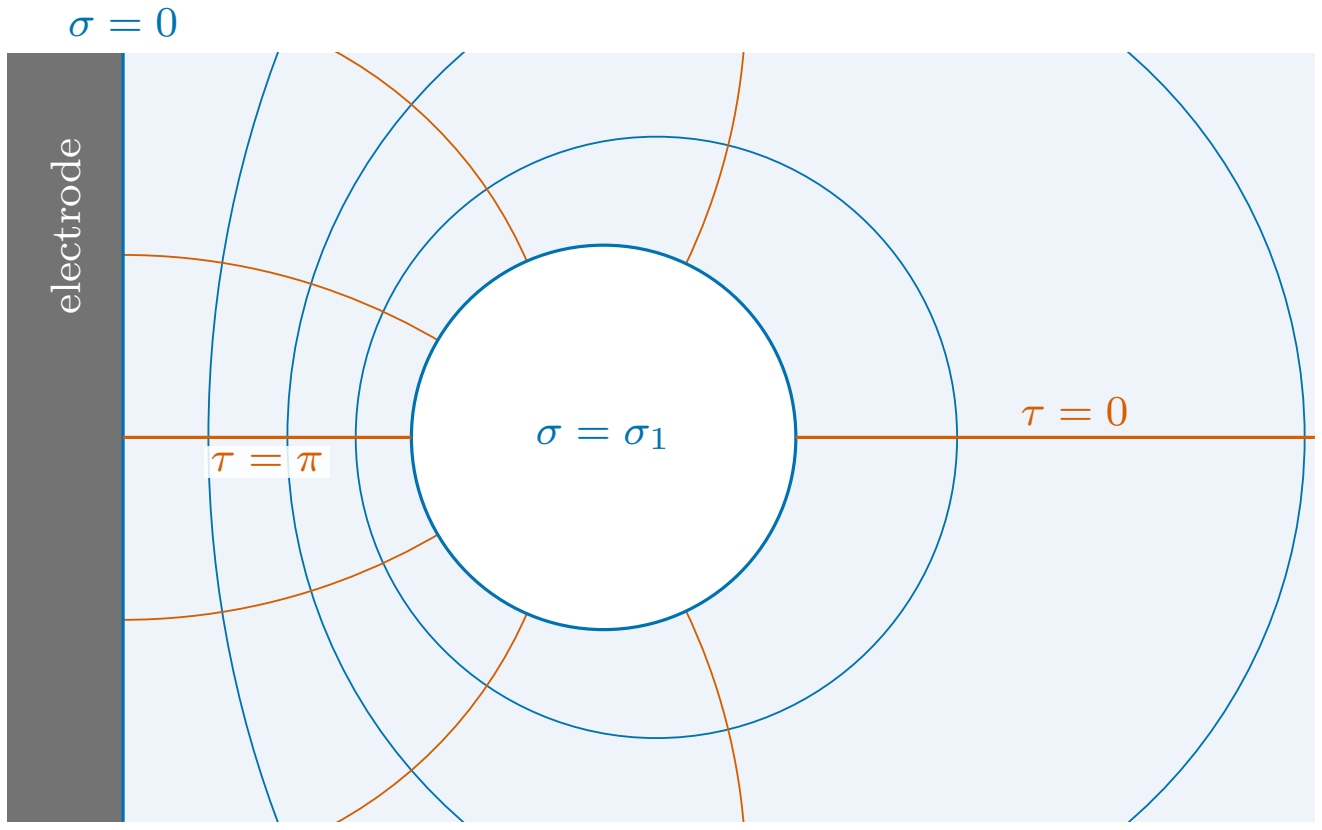

We solve the local equations on a grid
in the bispherical coordinates \((\sigma,\tau)\) drawn in Fig.~\ref{fig:app_bispherical}.
In these coordinates,
the cavity surface and the electrode plane
are the coordinate surfaces \(\sigma=\sigma_1\) and \(\sigma=0\),
with \(\cosh\sigma_1=d/a\).
The solvent region maps onto the rectangle
\(0<\sigma<\sigma_1\), \(0<\tau<\pi\),
with the point at infinity at \(\sigma=\tau=0\),
so the grid needs no outer cutoff.
We place \(N\) uniformly spaced points along each coordinate
and integrate the free-energy densities with the trapezoidal rule.

\begin{figure*}[t]
    \centering
    \includegraphics[width=\textwidth]{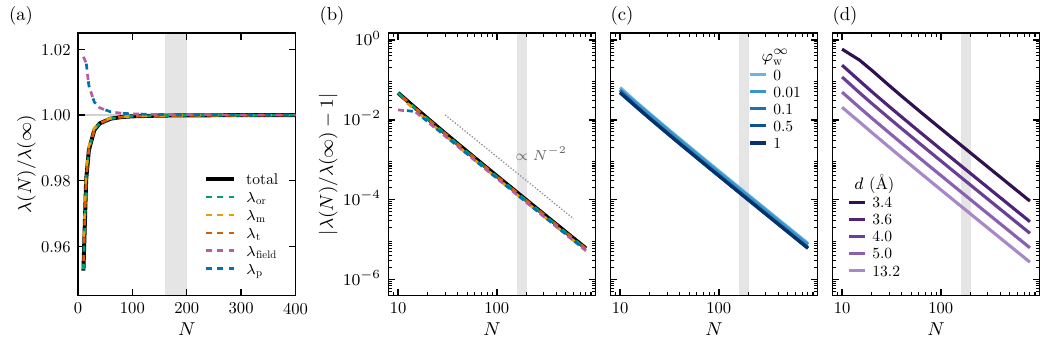}
    \caption{
        Grid convergence of the reorganization free energy $\lambda$
        for \ch{Fe^3+}$\to$\ch{Fe^2+}
        with $a=3.31~\text{\AA}$
        near a metallic electrode at $T=300$~K.
        $N$ is the number of grid points
        along each bispherical coordinate,
        and $\lambda(\infty)$ is extrapolated
        from $N=400$, $600$, and $800$
        assuming an error proportional to $(N-1)^{-2}$.
        (a)~$\lambda$ and its terms
        [Eq.~\eqref{eq:reorg_decomposition}],
        each divided by its own $\lambda(\infty)$,
        in an equal-volume water--methanol mixture
        at $d=5~\text{\AA}$.
        (b)~Their relative errors.
        (c)~Relative error of $\lambda$ at $d=5~\text{\AA}$
        for several bulk water volume fractions
        $\varphi_{\rm w}^{\infty}$.
        (d)~Relative error of $\lambda$ in pure water
        for several distances $d$.
        Gray bands mark the default grid resolutions,
        $N=160$ (mixtures) and $N=200$ (pure solvents).
    }
    \label{fig:app_convergence}
\end{figure*}

We measure the grid error against the limit \(\lambda(\infty)\)
of an infinitely fine grid.
The trapezoidal rule on a uniform grid
has an error proportional to the square of the grid spacing,
and the spacing scales as \(1/(N-1)\).
We therefore fit
\(\lambda(N)=\lambda(\infty)+c/(N-1)^2\)
to the three finest grids, \(N=400\), \(600\), and \(800\),
by least squares,
and do the same for each term.
The fit reproduces all three values to within \(10^{-7}\)~kcal/mol,
and \(\lambda(\infty)\) differs from \(\lambda(800)\)
by less than \(0.01\%\).

In Fig.~\ref{fig:app_convergence}(a),
\(\lambda\) and each of its terms
are divided by their own \(\lambda(\infty)\)
and plotted as the grid is refined.
Even the coarsest grid, \(N=10\),
gives every quantity to within \(5\%\).
Coarse grids underestimate the magnitude
of \(\lambda\), \(\lambda_{\rm or}\), \(\lambda_{\rm m}\), and \(\lambda_{\rm t}\)
and overestimate that of \(\lambdap\) and \(\lambda_{\rm field}\),
so the curves approach \(1\) from opposite sides.
By \(N\approx100\), every curve has leveled off.

The relative errors in Fig.~\ref{fig:app_convergence}(b)
fall on a single line proportional to \(N^{-2}\),
as expected for the trapezoidal rule.
Only \(\lambdap\) and \(\lambda_{\rm field}\)
depart from it, and only on the two coarsest grids.
Apart from these coarse grids, every term converges
at the same relative rate as \(\lambda\),
and at \(N=200\) each lies within \(0.01\%\) of its \(\lambda(\infty)\),
so the decomposition in the Results
is as well converged as \(\lambda\) itself.

The composition hardly affects convergence,
and the curves for water volume fractions from \(0\) to \(1\)
in Fig.~\ref{fig:app_convergence}(c)
nearly coincide.
At \(N=160\), the relative error in \(\lambda\)
ranges from \(0.015\%\) in the mixtures
to \(0.020\%\) in pure methanol.
Pure methanol has the largest relative error
only because its \(\lambda\) is less than half that of the mixtures,
and its absolute error is the smallest.

Convergence is slower close to the electrode,
as shown in Fig.~\ref{fig:app_convergence}(d).
The curves stay parallel,
so the error still decreases as \(N^{-2}\),
but its prefactor grows as the ion approaches the electrode,
likely because the solvent between them
becomes a thin layer in which the field changes over a short distance.
In pure water at \(N=200\),
the relative error is \(0.004\%\) at \(d=13.2~\text{\AA}\),
\(0.01\%\) at \(d=5.0~\text{\AA}\),
\(0.05\%\) at \(d=3.6~\text{\AA}\),
and \(0.15\%\) at \(d=3.4~\text{\AA}\).

Unless stated otherwise,
we compute \(\lambda\)
with \(N=200\) in pure solvents,
as in Figs.~\ref{fig:res_ion}(c), \ref{fig:res_capacity}(b), \ref{fig:res_electrode_water},
and~\ref{fig:res_electrode_shell},
and with \(N=160\) in mixtures,
as in Figs.~\ref{fig:res_nonpolar} and~\ref{fig:res_water_methanol}.
We use \(N=400\) for the local permittivity and alignment
in Figs.~\ref{fig:res_ion}(a) and~\ref{fig:res_ion}(b)
and the dilute-limit guides in Fig.~\ref{fig:res_nonpolar}.
For the shell profiles in Fig.~\ref{fig:res_capacity}(c),
we sample the radial contribution \(\mathrm d\lambda/\mathrm dr\) with \(N=600\).
At these resolutions,
\(\lambda\) is within \(0.01\)~kcal/mol (\(0.1\%\))
of its value on the finest grid tested
in every case checked,
including an ion almost touching the electrode
(\(a=4.8~\text{\AA}\) at \(d=5~\text{\AA}\))
and water volume fractions in methanol
down to \(\varphi_{\rm w}^{\infty}=10^{-9}\).
The exception is a wall without an image (\(\kappa_{\rm im}=0\)),
next to which \(\lambda\) converges only as \(1/N\).
At \(N=200\) and \(d=5~\text{\AA}\),
it lies about \(0.4\%\) below its converged value.
In Figs.~\ref{fig:res_electrode_water} and~\ref{fig:res_electrode_shell},
we therefore divide each DSCFT drop
by the linear-response drop summed over the same grid,
so that this error cancels in the ratios.
The ratios change by at most \(0.004\) between \(N=200\) and \(N=400\).

\section{Molecular parameters of a pure liquid}
\label{app:parameter_map}

A pure liquid has three molecular parameters,
\(v\), \(\bar\mu\), and \(\alpha\).
With \(\varphi=1\), the susceptibilities of
Eqs.~\eqref{eq:chi_or_def} and~\eqref{eq:chi_el_def}
give, in the weak-field limit,
\begin{equation}
    \varepsilon_\infty-1=\frac{\alpha}{\varepsilon_0v},
    \qquad
    \varepsilon_{\rm s}-\varepsilon_\infty
    =\frac{\beta\bar\mu^2}{3\varepsilon_0v},
    \label{eq:pure_liquid_permittivities}
\end{equation}
while the dipole density \(\bar\mu/v\)
is the saturated orientational polarization,
the strong-field limit of
\(P_{\rm or}=(\bar\mu/v)\mathcal L(\beta\bar\mu E)\).
All three quantities are products of powers of
\(v\), \(\bar\mu\), and \(\alpha\),
so at fixed temperature the logarithms
\(\ln(\varepsilon_\infty-1)\),
\(\ln(\varepsilon_{\rm s}-\varepsilon_\infty)\),
and \(\ln(\bar\mu/v)\)
are linear in
\((\ln v,\ln\bar\mu,\ln\alpha)\),
up to constants,
with the matrix
\begin{equation}
    \begin{pmatrix}
        -1 & 0 & 1\\
        -1 & 2 & 0\\
        -1 & 1 & 0
    \end{pmatrix}.
\end{equation}
Its determinant is one,
so the map is one-to-one.
Inverting it gives
\begin{equation}
\begin{aligned}
    \bar\mu
    &=
    \frac{3\varepsilon_0\kT(\varepsilon_{\rm s}-\varepsilon_\infty)}
    {\bar\mu/v},
    \qquad
    v
    =
    \frac{3\varepsilon_0\kT(\varepsilon_{\rm s}-\varepsilon_\infty)}
    {(\bar\mu/v)^2},
    \\
    \alpha
    &=
    \varepsilon_0v(\varepsilon_\infty-1),
\end{aligned}
\end{equation}
so \(\varepsilon_\infty\), \(\varepsilon_{\rm s}\), and \(\bar\mu/v\)
specify the liquid as completely as \(v\), \(\bar\mu\), and \(\alpha\).
The two permittivities alone fix only
\(\alpha/v\) and \(\bar\mu^2/v\),
which leaves one free molecular parameter.
Choosing it as \(\bar\mu/v\)
generates the family of liquids in Fig.~\ref{fig:res_capacity},
all with the same linear response.
In the nonpolar limit, \(\bar\mu=0\) and
\(\varepsilon_{\rm s}=\varepsilon_\infty\),
and only \(\alpha/v\) is fixed.

\section{Molecular dynamics simulations}
\label{app:md_methods}

Constant-potential molecular dynamics simulations were run
with OpenMM~8.6
\cite{eastmanOpenMM8Molecular2024}
to sample vertical energy gaps of the \ch{Fe^3+}/\ch{Fe^2+} couple
near a metallic electrode
at zero applied potential.
We ran simulations at twelve nominal water--methanol compositions,
each with three independent replicas.

Both electrodes were three-layer Fe(110) slabs
with lateral dimensions $37.26\times36.48$~\text{\AA}$^2$.
The water--methanol mixture filled the $\sim80$~\text{\AA} gap between the two electrodes.
The number of solvent molecules
at each nominal composition
and the equilibrated electrode separation
are given in Table~\ref{tab:md_composition}.
The molecule counts vary linearly between the two pure liquids,
as for ideal mixing,
so the separation is up to $2.6\%$ smaller
at intermediate compositions,
reflecting the volume contraction of water--methanol mixtures
\cite{mikhailDensitiesViscositiesMethanolWater1961}.
A single Fe ion, with no counter-ions,
was placed $5$~\text{\AA} above the surface of one electrode.
All electrode atoms and the ion were frozen in place,
and since the total charge on the electrodes
is the opposite of the ion charge,
the simulation was always neutral.

\begin{table}[b]
    \caption{
        Numbers of water and methanol molecules
        in the simulations at each nominal bulk water volume fraction $\varphi_{\rm w}^{\infty}$,
        the equilibrated separation between the surface atomic planes
        of the two electrodes,
        averaged over three replicas,
        which agree to within $0.15$~\text{\AA},
        and the reorganization free energy $\lambda_{\rm MD}$ in kcal/mol
        [Eq.~\eqref{eq:md_lambda_slope}].
    }
    \label{tab:md_composition}
    \begin{tabular*}{\columnwidth}{@{\extracolsep{\fill}}ccccc}
        \toprule
        $\varphi_{\rm w}^{\infty}$ & $n_{\rm water}$ & $n_{\rm methanol}$ & Separation (\text{\AA})
        & $\lambda_{\rm MD}$ (kcal/mol)\\
        \midrule
        $0.00$ & $0$ & $1608$ & $80.1$ & $31.9\pm0.1$ \\
        $0.05$ & $181$ & $1528$ & $79.7$ & $44.1\pm0.6$ \\
        $0.10$ & $362$ & $1447$ & $79.2$ & $46.4\pm0.5$ \\
        $0.20$ & $725$ & $1286$ & $78.6$ & $46.9\pm0.6$ \\
        $0.30$ & $1087$ & $1126$ & $78.4$ & $47.5\pm0.2$ \\
        $0.40$ & $1450$ & $965$ & $78.3$ & $47.7\pm0.1$ \\
        $0.50$ & $1812$ & $804$ & $78.3$ & $48.6\pm0.2$ \\
        $0.60$ & $2175$ & $643$ & $78.6$ & $48.3\pm0.5$ \\
        $0.70$ & $2537$ & $482$ & $78.9$ & $48.3\pm0.1$ \\
        $0.80$ & $2900$ & $322$ & $79.5$ & $48.6\pm0.2$ \\
        $0.90$ & $3262$ & $161$ & $80.0$ & $48.9\pm0.1$ \\
        $1.00$ & $3625$ & $0$ & $80.6$ & $48.8\pm0.1$ \\
        \bottomrule
    \end{tabular*}
\end{table}

Water was described by the SPC/E model
\cite{berendsenMissingTermEffective1987}
and methanol by the TraPPE-UA model \cite{chenMonteCarloCalculations2001}.
This combination has been used in previous simulations
of water--methanol mixtures
\cite{pozarMicroscopicStructureCold2016, damascenoborgesInsightsMechanismWateralcohol2018}
and benchmarked against the experimental density,
excess volume, and permittivity of these mixtures
\cite{sanchezMolecularDynamicsSimulations2019}.
Interactions between the metallic electrode
and the solvent molecules were described by the INTERFACE parameters for Fe
\cite{kanhaiyaAccurateSimulationSurfaces2021}.
Cross terms followed Lorentz--Berthelot rules,
and Lennard-Jones interactions were truncated at $12$~\text{\AA}
without tail corrections.
The same force field was used for both oxidation states
\cite{liRationalDesignParticle2013, liParameterizationHighlyChargedMetal2015},
so the energy gap was purely due to changes in electrostatic interactions.

Electrode charges were computed with the finite-field method
\cite{dufilsSimulatingElectrochemicalSystems2019,
scalfiMolecularSimulationElectrodeSolution2021}.
This method kept the cell periodic in all three directions
with no vacuum gap,
so Coulomb interactions were evaluated by standard
three-dimensional particle-mesh Ewald summation
\cite{essmannSmoothParticleMesh1995}.
The Ewald error tolerance was $2\times10^{-4}$,
with the same $12$~\text{\AA} real-space cutoff
as the Lennard-Jones interactions.
The fluctuating charge density in the electrode
was represented by atom-centered Gaussian distributions
\cite{siepmannInfluenceSurfaceTopology1995,reedElectrochemicalInterfaceIonic2007},
\begin{equation}
    \rho_{\rm elec}(\bv r)
    =\sum_{j}q_j\,\eta^3\pi^{-3/2}
    e^{-\eta^2|\bv r-\bv r_j|^2},
    \label{eq:md_gaussian_charges}
\end{equation}
with $\eta=1.979$~\text{\AA}$^{-1}$,
following earlier work \cite{coelloescalanteMicroscopicOriginTwistDependent2024}.

The vertical energy gap $\Delta E=E_{3+}-E_{2+}$
is the change in energy when the ion charge is switched
from $+2$ to $+3$
while the solvent configuration is held fixed.
Under linear response, its mean $\langle\Delta E\rangle$
varies linearly along a coupling path between the two redox states,
with a slope set by $\lambda$
\cite{kingInvestigationFreeEnergy1990, tateyamaDensityfunctionalMoleculardynamicsStudy2005}.
Because the oxidation states differ only in the ion charge,
states along this path were
obtained by assigning the ion a fractional charge
\cite{blumbergerRedoxFreeEnergies2006}.
To estimate the slope more precisely,
we sampled five windows for each replica at each composition,
with the solvent equilibrated and propagated at ion charge
$q_\xi=(2+\xi)e$, where $\xi\in\{0,0.25,0.5,0.75,1\}$.
Here, $\xi = 0$ corresponds to \ch{Fe^2+} and $\xi = 1$ corresponds to \ch{Fe^3+}.

\begin{figure}[t]
    \centering
    \includegraphics[width=\columnwidth]{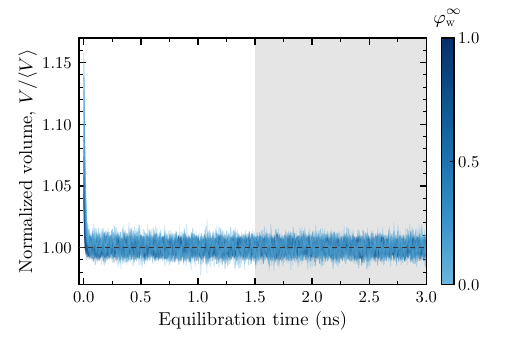}
    \caption{
        Volume equilibration of the molecular dynamics systems at $300$~K
        and $1$~bar with the ion in the \ch{Fe^3+} state.
        Each curve is one of three independent replicas at each of twelve
        nominal water volume fractions $\varphi_{\rm w}^{\infty}$ (color).
        The cell volume $V(t)$ is normalized by its own mean
        $\langle V\rangle$ over $1.5$--$3$~ns (gray region).
        This mean sets the volume for the subsequent constant-volume simulations.
        The lateral area is fixed, so changes in volume arise from changes
        in the electrode separation.
        All recorded $1$~ps samples are shown.
    }
    \label{fig:md_volume_equilibration}
\end{figure}

The simulations used a Langevin integrator
\cite{zhangUnifiedEfficientThermostat2019}
at $300$~K,
a friction coefficient of $1$~ps$^{-1}$, and a $2$~fs time step.
After energy minimization,
we equilibrated the cell volume for $3$~ns at $1$~bar
with the ion as \ch{Fe^3+},
using an anisotropic Monte Carlo barostat that scales only the box height
\cite{chowIsothermalisobaricMolecularDynamics1995, aqvistMolecularDynamicsSimulations2004}.
The mean electrode separation over the last $1.5$~ns,
the gray region in Fig.~\ref{fig:md_volume_equilibration},
set the box height for the constant-volume simulations that followed.
Each window was then equilibrated for a further $2$~ns at constant volume,
followed by a $10$~ns production run.

During production, $\Delta E$ was evaluated every $1$~ps
($10{,}000$ measurements per replica per window)
by setting the ion charge to $+3$ and then to $+2$,
with the electrode atomic charges re-solved at constant potential for each
and all solvent positions held fixed.
Even in the intermediate charging windows,
the recorded observable is this same endpoint energy difference $E_{3+}-E_{2+}$,
while $q_\xi$ governs which solvent configurations are sampled.
For each replica, $\lambda_{\rm MD}$ follows from
a weighted linear fit of the five window-mean gaps versus $\xi$,
\begin{equation}
    \lambda_{\rm MD}=-\tfrac12\,\dd\langle\Delta E\rangle_\xi/\dd\xi,
    \label{eq:md_lambda_slope}
\end{equation}
and the reported $\lambda_{\rm MD}$ is the average over the three replicas
($\lambda_{\rm MD}=31.89$~kcal/mol in pure methanol).
For the saturation test in Sec.~\ref{sec:res_md},
we also evaluated the variance estimate
$\beta\langle(\delta\Delta E)^2\rangle_\xi/2$,
with $\delta\Delta E=\Delta E-\langle\Delta E\rangle_\xi$,
from the $10{,}000$ gaps in each replica and window.
Under linear response it equals $\lambda_{\rm MD}$ in every window
\cite{kingInvestigationFreeEnergy1990, tateyamaDensityfunctionalMoleculardynamicsStudy2005}.
In the endpoint windows of pure methanol, the variance estimate is
$28.5\pm0.2$~kcal/mol around \ch{Fe^3+}
and $36.6\pm1.2$~kcal/mol around \ch{Fe^2+},
and in pure water
$47.6\pm0.2$ and $49.5\pm0.3$~kcal/mol.
In pure methanol,
the \ch{Fe^3+}-to-\ch{Fe^2+} ratio of the unnormalized gap variances
is below $1$ in every replica
and in both $5$~ns halves of each run.
All MD estimates are averaged over the three replicas,
and uncertainties are one standard error across replicas.

\subsection{Free-energy wells and curvature comparison}
\label{app:md_wells}

The data in Fig.~\ref{fig:res_md_wells} came only from the pure-methanol simulations
($5$ charging windows $\times$ $3$ replicas $\times$ $10{,}000$ gaps
$= 150{,}000$ measurements).
The MD wells in Fig.~\ref{fig:res_md_wells}(a) were constructed
from the two endpoint ensembles
($30{,}000$ gaps each for \ch{Fe^3+} and \ch{Fe^2+}),
processed replica by replica.
For each replica, the $10{,}000$ energy gaps were sorted into $80$ bins
spanning five standard deviations on either side of the replica mean
(bin width $0.125$ std.~dev.),
and each bin's probability density $P$ was converted to a free energy
via $G/\kT=-\ln P+\text{const}$.
A quadratic fit to bins within $2.5\,\kT$ of the minimum
set the horizontal and vertical origins of each replica well,
while the plotted heights remained the raw histogram values.
The horizontal displacements were scaled by $\sqrt{2\kT\lambda_{\rm MD}}$
using the common five-window value $\lambda_{\rm MD}=31.89$~kcal/mol,
and corresponding bin positions and heights were averaged across the three replicas.
We retained bins that were populated in all three replicas
and whose mean scaled displacement lay within $\pm 3$,
which yielded $50$ \ch{Fe^3+} points and $44$ \ch{Fe^2+} points.
In Fig.~\ref{fig:res_md_wells}(b), the dimensionless linear-response
parabola $G_{\rm lin}/\kT=(\delta\Delta E)^2/(4\kT\lambda_{\rm MD})$
was subtracted from those same $94$ points, with error bars giving one standard error
across the three replicas.
In Fig.~\ref{fig:res_md_wells}(c), each charging window was reduced
to a single point by dividing each replica's gap variance
by $2\kT\lambda_{\rm MD}$ and plotting the three-replica mean and standard error.

The solid DSCFT curves in Fig.~\ref{fig:res_md_wells} were generated
from a deterministic sweep of $141$ ion charges
from $4.5e$ down to $1.0e$ in steps of $0.025e$.
At each charge, the solvent was equilibrated around the ion,
the slow orientational polarization was held fixed,
and the free energy was evaluated at \ch{Fe^3+} and \ch{Fe^2+}
with electronic polarization allowed to relax.
This yielded both well heights and, from their difference,
the energy-gap coordinate $\Delta E$;
extending the ion charge beyond $3e$ and $2e$
traced the outer flanks of each well.
For Fig.~\ref{fig:res_md_wells}(a), each well was centered at its equilibrium
minimum, scaled by the DSCFT $\lambda$ averaged over reduction and oxidation
($5.814$~kcal/mol in pure methanol),
and linearly interpolated onto $301$ horizontal positions for plotting;
in Fig.~\ref{fig:res_md_wells}(b), the same dimensionless
linear-response parabola was subtracted.
For Fig.~\ref{fig:res_md_wells}(c), the $41$ ion charges
between $3e$ and $2e$, parameterized as $(3-\zeta)e$,
defined the local fluctuation strength from the well curvature,
$(2\lambda\,\partial^2 G/\partial\Delta E^2)^{-1}
=\lvert\dd\Delta E/\dd\zeta\rvert/(2\lambda)$.

\section{Cavity convention and literature benchmarks}
\label{app:cavity_convention}

Zhuang and Wang give each charge state its own cavity
\cite{zhuangMolecularlyBasedTheory2015,zhuangMolecularBasedTheoryElectronTransfer2016}.
When they calculate
$\lambda = G_{\rm solv}^{\mathrm{P|R}} - G_{\rm solv}^{\mathrm{P}}$,
the product ($\mathrm{P}$) state has the product radius \(a_{\rm P}\),
while the nonequilibrium ($\mathrm{P|R}$) state keeps the reactant radius \(a_{\rm R}\).
With this convention and their two-ion self-exchange geometry,
our solver reproduces to within 1.1\%
the 14 bare-ion values
in their Table~I \cite{zhuangMolecularlyBasedTheory2015}
and nine points digitized from their Fig.~2
\cite{zhuangMolecularBasedTheoryElectronTransfer2016}.

For a single ion near an electrode,
this convention can lead to a negative \(\lambda\).
With the bare radii of \ch{Fe^2+} and \ch{Fe^3+},
\(0.92\) and \(0.785~\text{\AA}\),
reduction and oxidation in water give
\(-42.1\) and \(133.7\)~kcal/mol
at \(d=5~\text{\AA}\) and \(T=300\)~K.
In the two-ion self-exchange, the two radii swap,
so the solvent region keeps its volume between \(\mathrm{P|R}\) and \(\mathrm{P}\).
For a single ion, nothing offsets the change of the cavity,
and \(\lambda\) also contains the change in solvation free energy
from resizing the cavity at fixed product charge.
On reduction, the smaller \ch{Fe^3+} cavity of \(\mathrm{P|R}\)
lets solvent approach the product charge more closely than in \(\mathrm{P}\),
which outweighs the cost of reorganization and makes \(\lambda\) negative.
Such behavior is unphysical,
so we give both charge states the same cavity radius.
The two states then share the solvent-accessible domain \(\mathcal S\)
and hold the same volume of solvent,
so \(\lambda\) is nonnegative
and measures only how the solvent rearranges around the ion.

\clearpage
\bibliographystyle{aipnum4-2}
\bibliography{references}

\end{document}